\documentclass[acmsmall,screen]{acmart}

\usepackage{amsmath} 
\usepackage{algorithm}
\usepackage{algorithmicx}
\usepackage{algpseudocode}
\usepackage{graphicx}
\usepackage{textcomp}
\usepackage{xcolor}
\usepackage{array}

\usepackage{booktabs, multicol, multirow}
\usepackage{multirow}
\usepackage{listings}
\usepackage{pifont}
\usepackage{xcolor}
\usepackage{caption}

\newcommand{\sqlid}[1]{{\small\texttt{#1}}}

\newcommand{\myparagraph}[1]{%
  \par\noindent\textbf{#1.} %
}

\definecolor{darkgreen}{rgb}{0, 0.39, 0}
\definecolor{mediumgreen}{rgb}{0, 0, 0}
\definecolor{seagreen}{rgb}{0.18, 0.55, 0.34}

\definecolor{custom-gray}{cmyk}{0, 0, 0, 0.7}

\usepackage{xcolor}
\usepackage[most]{tcolorbox}
\usepackage{listings}
\usepackage{enumitem}
\usepackage{hyperref}
\usepackage{cleveref}

\tcbset{
  before skip=3pt,  
  after skip=3pt,   
  top=2pt,          
  bottom=2pt        
}

\newlength{\casecolgap}
\lstdefinestyle{rdcode}{
  language=SQL,
  basicstyle=\ttfamily\footnotesize,
  keywordstyle=\color{blue},
  commentstyle=\color{darkgreen},
  stringstyle=\color{black},
  showstringspaces=false,
  columns=fullflexible,
  keepspaces=true,
  breaklines=true,
  breakatwhitespace=false,
  frame=none,
  aboveskip=0pt,
  belowskip=0pt
}

\newtcolorbox{codeexample}{
  enhanced,
  colback=gray!8,
  frame hidden,
  boxsep=0pt,
  left=1mm,
  right=1mm,
  top=1mm,
  bottom=1mm,
  fontupper=\scriptsize,
  before skip=0pt,
  after skip=0pt
}

\renewcommand\footnotetextcopyrightpermission[1]{}
\definecolor{mediumgreen}{rgb}{0, 0.5, 0}  

\definecolor{custom-gray}{cmyk}{0, 0, 0, 0.7, 1.00}
\usepackage[most]{tcolorbox}
\usepackage{cleveref}
\newtcbtheorem[no counter]{Summary}{\hskip-0.97em}{enhanced,drop shadow={black!50!white},
 coltitle=white,
 top=0.15in,
 attach boxed title to top left=
 {xshift=1.5em,yshift=-\tcboxedtitleheight/2},
 boxed title style={size=small,colback=custom-gray}
}{summary}

\newcommand{\xw}[1]{{\color{red}[#1]}}

\newcommand{\lizhi}[1]{{\color{orange}[Lizhi: #1]}}

\AtBeginDocument{%
  }

\setcopyright{acmlicensed}
\copyrightyear{2027}
\acmYear{2027}
\acmDOI{XXXXXXX.XXXXXXX}
\acmConference[xxx 20xx]{x}{x}{x}

\begin{document}

\title{Studying and Benchmarking Automated Test Generation for SQL
}

\author{Xiaohui Wang}
\email{x362wang@uwaterloo.ca}
\affiliation{\institution{University of Waterloo}\city{Waterloo}\country{Canada}}
\author{Tianqin Meng}
\email{s52meng@uwaterloo.ca}
\affiliation{\institution{University of Waterloo}\city{Waterloo}\country{Canada}}
\author{Chloe Wei}
\email{c65wei@uwaterloo.ca}
\affiliation{\institution{University of Waterloo}\city{Waterloo}\country{Canada}}
\author{Lizhi Liao}
\email{lizhi.liao@uoguelph.ca}
\affiliation{\institution{University of Guelph}\city{Guelph}\country{Canada}}
\author{Weiyi Shang}
\email{wshang@uwaterloo.ca}
\affiliation{\institution{University of Waterloo}\city{Waterloo}\country{Canada}}
\author{Andrei Toma}
\email{andrei.toma@era-ehs.com}
\affiliation{\institution{ERA Environmental Management Solutions}\city{Montreal}\country{Canada}}
\author{Catalin Sporea}
\email{steve.sporea@era-ehs.com}
\affiliation{\institution{ERA Environmental Management Solutions}\city{Montreal}\country{Canada}}
\author{Sarah Sajedi}
\email{sarah.sajedi@era-ehs.com}
\affiliation{\institution{ERA Environmental Management Solutions}\city{Montreal}\country{Canada}}

\renewcommand{\shortauthors}{Xiaohui et al.}

\begin{abstract}
SQL routines implement data retrieval, business logic, and persistent state changes, but unit testing them is labor-intensive because tests must recreate schema context, database state, dependencies, side effects, and execution assumptions. While LLMs show promise for automated test generation, most evidence focuses on conventional programming languages like Java. SQL routines pose a distinct challenge because routines are query-oriented and tightly coupled to database state.

This paper first presents an empirical study of LLM-based SQL test generation on four open-source SQL projects (TPC-H, TPC-DS, Wide World Importers, and BEAVER) and an industrial project from Company A. On open-source subjects, one-shot generation succeeds on 1,236 of 2,470 test cases (50.0\%), while an agent-based generation improves success to 1,762 of 2,450 cases (71.9\%). Company A remains substantially harder: one-shot generation succeeds on 103 of 427 test cases (24.1\%), and the agent-based generation succeeds on 222 of 430 cases (51.6\%).
To explore the challenges of testing industrial SQL routines, we analyze unsuccessful routines from Company A and derive six challenge families: Hidden Dependencies, Stateful Data and Side Effects, Runtime-Constructed Context, Transaction and Test-Isolation Interaction, Environment-Coupled Logic, and Non-Trivial Behavioral Oracle. These challenges indicate that industrial SQL test generation often requires reconstructing required database state, object dependencies, execution conditions, and complex behavioral contracts that are underrepresented in existing open-source projects.
Based on these findings, we propose a taxonomy-guided benchmark that augments open-source SQL routines with industrial-style challenge characteristics. The resulting BenchWWI contains 90 validated variants derived from 46 WWI seeds, covers all six challenge families, and largely reduces test-generation performance compared with the original seeds. Overall, our study provides both an empirical characterization of industrial SQL testing challenges and a benchmark for more realistic evaluation of LLM-based SQL test generation.
\end{abstract}



\maketitle

\section{Introduction}
\label{sec:introduction}
Executing application logic inside the database server can improve the throughput and response time of data-intensive applications, primarily by reducing the movement of raw data between the database and the application layer \cite{abdul2020sptesting,fischer2013towards,durham2014model}. This also encourages reusable database logic to be stored and executed directly on the server, where it can be shared across applications and queries. Such logic, commonly implemented as SQL routines, is a critical component of many software systems, supporting tasks such as data retrieval, validation, business-rule enforcement, reporting, and persistent state changes \cite{eisenberg1996spstandard,mohamed2014relational}.
Testing them is labor-intensive because a useful SQL unit test must reconstruct the target routine, prepare the required schema context, dependencies, and setup data, and ensure that side effects and execution assumptions are properly handled \cite{chays2000framework,abdul2020sptesting,Liao0SSTS23,gobert2023bestsqlsurvey}.

Large language models (LLMs) have shown strong potential for automated test generation.
Existing work, however, has mostly focused on conventional functional code written in programming languages such as Java \cite{schafer2023empirical, hossain2025togll, alagarsamy2024a3test},
where functions are typically assumed to depend only on their input arguments and produce no observable side effects \cite{hughes1989functional, peyton1993imperative}.
SQL routines present a different testing problem because they are query-oriented and tightly coupled with database state \cite{chays2000framework, qiu2013coevolution, gobert2023bestsqlsurvey}. Therefore, their correctness depends not only on the statement itself, but also on schemas, constraints, table contents, dependent routines, transactions, temporary objects, and cross-database dependencies.

As a result, SQL unit-test generation is more than just a pure test-input generation task. Instead, a SQL test must reconstruct the execution context in which the routine can run and expose observable behavior \cite{chays2000framework}.
Syntactic validity alone is insufficient because a generated test may still fail by referencing invalid objects, constructing impossible setup data, violating transaction assumptions, missing required dependencies, or asserting behavior that does not match the intended database state \cite{gobert2023bestsqlsurvey}. 
A valid SQL unit test must therefore be executable and semantically consistent with the database state it constructs.

In this paper, we study how well LLMs can generate valid unit tests for SQL routines across both open-source and industrial SQL subjects. Our target open-source subjects include TPC-H, TPC-DS, Wide World Importers (WWI), and BEAVER. 
Together, they include 22 TPC-H queries, 103 TPC-DS queries, 136 WWI stored procedures, 11 WWI functions, and 209 BEAVER queries, with query workloads converted into callable T-SQL targets where needed. To study whether results on these subjects reflect industrial practice, we further evaluate 78 stored procedures and 22 functions sampled from an industrial SQL Server project at Company A, reporting only disclosure-safe aggregate results.
Our study results show that LLMs can generate valid SQL tests. However, their effectiveness differs sharply between open-source and industrial subjects. On the four open-source subjects, one-shot generation produces 2,470 test cases, of which 1,236 pass (50.0\%). Adding execution feedback through an agent-based configuration improves the result to 1,762 passing cases out of 2,450 cases (71.9\%). However, Company A remains substantially harder, with one-shot generation passes only 103 of 427 test cases (24.1\%) and agent-based generation passes 222 of 430 cases (51.6\%). Thus, while execution feedback helps repair generated tests, it yields smaller gains on industrial SQL routines than on open-source routines.

We therefore further analyze the failed Company A cases. This analysis leads to a taxonomy of six recurring challenge families: Hidden Dependencies, Stateful Data and Side Effects, Runtime-Constructed Context, Transaction and Test-Isolation Interaction, Environment-Coupled Logic, and Non-Trivial Behavioral Oracle. These challenges show that many failures are not simple syntax or API mistakes. Instead, they arise because the generated test must reconstruct dependencies that are not visible in the target routine, prepare database state, satisfy execution conditions, respect framework or environment assumptions, and check behavior with a meaningful oracle.

This taxonomy also suggests that existing open-source subjects do not fully exercise the kinds of context reconstruction required in industrial SQL testing.
To address this gap, we construct a taxonomy-guided benchmark using WWI as the seed subject, as it provides a reproducible SQL Server environment with richer database objects (e.g., stored procedures, functions, and views) and exhibits signals from a broader range of challenge families than the query-based benchmarks.

Each benchmark instance pairs a seed routine with an augmented variant targeting one challenge family.
Benchmark construction proceeds in three stages. We first sample and allocate WWI routines into balanced seed–child pairs, prioritizing seeds with high outcome observability, preservable behavior, and challenge-bearing capacity. We then construct LLM-based routine variants and helpers, followed by compilation validation, LLM-based review, and human review for quality assurance.
The resulting BenchWWI contains 90 validated variants derived from 46 WWI seeds and covers all six challenge families. Compared with the original seeds, the augmented variants substantially reduce test-generation performance and expose recurring challenges in compilation, test isolation, and other family-specific behaviors.

This paper makes the following contributions:
\vspace{-0.1cm}
\begin{itemize}
    \item We conduct an empirical study of LLM-based SQL test generation on
    four open-source SQL subjects and one industrial SQL Server project.

    \item We show that execution feedback yields smaller gains on industrial SQL routines than on open-source routines.

    \item We derive a six-family taxonomy of routine-level and execution-context
    challenges that explain why industrial SQL routines are difficult to test
    automatically.

    \item We propose a taxonomy-guided benchmark that augments executable
    open-source SQL routines with industrial-style challenge
    characteristics.
\end{itemize}

\noindent\textbf{Paper Organization.} Section~\ref{sec:setup} defines the study subjects and experimental setup.
Section~\ref{sec:RQ1} evaluates SQL test generation on the open-source and industrial subjects.
Section~\ref{sec:RQ2} analyzes unsuccessful industrial routines and derives a taxonomy of routine-level SQL test-generation challenges.
Section~\ref{sec:RQ3} presents the taxonomy-guided benchmark.
Section~\ref{sec:relatedWork} summarizes the related work.
Section~\ref{sec:ThreatsToValidity} discusses threats to validity. Section~\ref{sec:conclusion} concludes the paper.
Our released package is available at \url{https://anonymous.4open.science/r/fse27_sql-7117/}.




\section{Study Setup}
\label{sec:setup}
In this section, we define our research questions and describe the corresponding study setup.

\subsection{Research Questions}
Our study is organized around three research questions:

\begin{itemize}
    \item \textbf{RQ1:} How well does automated SQL test generation perform on
    open-source and industrial SQL projects? 

    \item \textbf{RQ2:} What challenges do LLMs face when generating SQL tests?

    \item \textbf{RQ3:} How can we build a more realistic benchmark for
    LLM-generated SQL tests? 
\end{itemize}

These three questions form a progressive study design.
RQ1 measures whether LLMs can generate valid SQL tests.
RQ2 explains the remaining failures by linking them to characteristics of SQL routines.
RQ3 uses these findings to build a benchmark by applying validated transformations, derived from industrially observed characteristics, to open-source routines.

\subsection{Open Source Projects}
We select four open-source SQL projects as study subjects since they are among the few publicly available projects that contain sufficiently complex stored procedures and functions for realistic evaluation. 
As shown in Table~\ref{tab:study-subjects}, the selected subjects span diverse database domains, SQL dialects, and target object types, including standardized analytical benchmarks (TPC-H \cite{tpcH} and TPC-DS \cite{tpcDS}), a native SQL Server application (WWI) \cite{microsoftWWI}, and enterprise schemas (BEAVER) \cite{chen2025beaverRepo}. 

\begin{table*}[!b]
    \centering
    \scriptsize
    \caption{Study subjects and test-target derivation.}
    \vspace{-0.4cm}
    \label{tab:study-subjects}
    \begin{tabular}{@{}p{0.08\textwidth}p{0.15\textwidth}p{0.12\textwidth}p{0.15\textwidth}p{0.4\textwidth}@{}}
        \toprule
        Subject & Domain & Schema scale & Test targets & Test target derivation \\
        \midrule
        TPC-H &
        Decision support &
        8 tables &
        22 analytical queries &
        Generate \texttt{qgen} queries, translate the schema and queries to T-SQL, and wrap each query as one inline table-valued function \\
        
        TPC-DS &
        Retail data warehouse &
        46 tables &
        103 analytical queries &
        Generate \texttt{dsqgen} queries, translate dialect-specific constructs to T-SQL, and wrap each result shape as one inline table-valued function \\
        
        WWI &
        SQL Server sample &
        54 tables, 26 views &
        136 stored procedures, 11 functions &
        Extract native SQL Server objects from the SSDT project; load tables and views as schema dependencies, and use stored procedures and functions directly as test targets \\
        
        BEAVER &
        Enterprise Text-to-SQL benchmark &
        463 tables &
        209 analytical queries &
        Extract gold SQL and table metadata from JSON artifacts, reconstruct schemas, translate Oracle/MySQL SQL to T-SQL, and wrap executable queries as inline table-valued functions \\
        
        Company A &
        Industrial SQL Server project &
        12,732 tables, 540 views  &
        78 stored procedures, 22 functions &
        Sample stored procedures and functions by code size and evaluate them directly as SQL Server test targets; report only disclosure-safe aggregate statistics \\
        \bottomrule
    \end{tabular}
    \vspace{-0.9em}
\end{table*}

\noindent \textbf{TPC-H} and \textbf{TPC-DS} are standard decision-support benchmarks. TPC-H provides a
compact business schema and 22 analytical queries over orders, line
items, customers, suppliers, parts, and regions. TPC-DS models a larger retail
data warehouse and includes more complex analytical SQL, such as multi-table
joins, grouping, date arithmetic, and ordering logic. 

\noindent \textbf{Wide World Importers (WWI)} is a Microsoft SQL Server sample application. Unlike
TPC-H and TPC-DS, WWI is already written in T-SQL and includes a richer
application-style database surface, including tables, stored procedures,
functions, views, sequences, and table types. We use WWI to evaluate test
generation on native SQL Server code, especially stored procedures and
functions that contain application logic rather than standalone analytical
queries.

\noindent \textbf{BEAVER} is an enterprise Text-to-SQL benchmark built from real-world data
warehouse and cloud-infrastructure databases. It contributes the largest schema
surface in our open-source projects, with 463 tables across one warehouse
schema and several OpenStack service schemas. BEAVER also broadens dialect
coverage: its warehouse queries originate from Oracle-style SQL, while its
cloud-infrastructure queries use MySQL-style SQL. 

\subsection{Industrial Subject}
We additionally study an industrial SQL project from Company A, a leading
provider of environmental management solutions for manufacturing companies.
Company A supports regulatory reporting for enterprises in industries such as automotive,
aerospace, oil and gas, and paints and coatings. Its database logic helps
generate regulatory reports, including the Toxic Release Inventory (TRI) and
the National Pollutant Release Inventory (NPRI). This setting is suitable for our study
since the database routines encode substantial business logic for a
real-world SQL Server application rather than only benchmark-style analytical
queries.

Company A's database is implemented in SQL Server, and the studied artifacts are written in T-SQL. 
Due to a Non-Disclosure Agreement, we cannot release Company A's
business code. Instead, we report only experimental results.
For the evaluation, we randomly sample 100 routines within a 10 KB size boundary from Company A, including both stored procedures and functions, to balance coverage with the substantial effort required for manual inspection. The 10 KB boundary is chosen to mitigate the influence of routine size and is based on the 99th percentile (10.25 KB) of the real-world enterprise dataset, Beaver. Each selected routine is represented as a test target and evaluated using the same experimental settings as the open-source projects.

\subsection{Deriving Test Targets}
We derive test targets by recovering each subject's query workload, routine
definitions, and schema metadata from its original artifacts. We then convert
the recovered SQL into executable T-SQL objects. We use T-SQL as
the common target dialect because our pipeline runs on SQL Server with the testing framework, \textit{tSQLt} \cite{tsqlt}.
We chose tSQLt as our SQL Server testing framework because it is the most mature and widely adopted open-source unit testing framework for T-SQL. It enables native T-SQL unit testing with test isolation, mocking, and CI integration, and is backed by the SQL Server ecosystem (including Redgate \cite{redgate}), making it a proven, production-ready solution rather than a toy framework.
In this paper, a \emph{test target} denotes one SQL routine or routine-like object for which the pipeline generates a tSQLt test suite.
We also briefly summarize how we derive the corresponding test target for each subject in Table~\ref{tab:study-subjects}.

For TPC-H, we generate the analytical queries by running \texttt{qgen} (official query generator distributed with TPC-H) for the provided templates. 
Afterward, we copy the official schema definition along with the supporting files, and then translate both the schema and generated queries into SQL Server-compatible T-SQL.
Since TPC-H consists of standalone \texttt{SELECT} queries, we wrap each translated query in an inline table-valued function named after its query identifier. This conversion provides a stable SQL Server object for test generation while preserving the original query body.

TPC-DS follows the same workflow but uses the official \texttt{dsqgen} tool to generate queries for the provided templates. We copy the official schema and supporting files, then translate the generated queries to T-SQL, and wrap each query as an inline table-valued function. Templates that produce multiple independent result sets are split into separate test targets.

For BEAVER, we reconstruct the workload and schema from the released metadata. The workload contains 121 data-warehouse queries and 88 cloud-infrastructure queries. We reconstruct the schema from recorded table definitions, then translate the mixed Oracle and MySQL dialects to T-SQL while preserving source database boundaries as SQL Server schemas. As with TPC-H and TPC-DS, each translated query is wrapped as an inline table-valued function.

We use WWI as the native T-SQL subject in our open-source set. We extract the schema and code objects directly from the SSDT project. The extracted schema includes table definitions and 26 dependent views, while the test targets comprise 136 stored procedures and 11 functions.
For Company A, the source artifacts are already T-SQL routines in a SQL Server database. 


\subsection{Model Selection}
We use an open-weight model for SQL test generation because SQL routines often
encode sensitive business logic. Even without production data, schema names,
control flow, side effects, and dependency structure can
reveal proprietary implementation details. A closed proprietary model would
therefore introduce security and privacy concerns for industrial SQL projects.
Accordingly, we select a model using three criteria: 1) it must be deployable through a controlled inference endpoint; 
2) it must provide strong code-generation capability, favoring large state-of-the-art models;
and (3) its deployment must satisfy the industrial partner's security and compliance requirements.

Based on these criteria, we use \texttt{gpt-oss-120b} \cite{openaiGptOss120b} as the test-generation
model throughout the study. 
In our implementation, both generation scripts call \texttt{gpt-oss-120b} through an Azure-configured inference endpoint and API key,
with officially recommended parameter settings \cite{openaiGptOss}: \texttt{temperature=1} and \texttt{top\_p=1}.

\section{Test Generation Performance}
\label{sec:RQ1}
In this section, we answer: \textbf{RQ1: How well does automated SQL test
generation perform on open-source and industrial SQL projects?}

\subsection{Motivation}
Automated SQL test generation is useful only if it can reliably produce
executable tests across diverse SQL routines.
SQL testing is challenging because generated tests must interact correctly with database schemas, dependencies, state, and the testing framework.
RQ1 therefore examines how well LLM-based generation performs on both open-source and industrial SQL projects, and whether execution-guided refinement improves its capability.

Evaluating this capability requires considering both reliability and breadth.
A high pass rate may reflect successful tests concentrated on only a small
subset of routines, while aggregate outcomes do not explain why tests fail.
We therefore complement test-case outcomes with
test-target coverage and failure analysis to assess generation breadth and remaining limitations after agent-based refinement.

\subsection{Approach}
We compare one-shot and agent-based generation over the same test-targets.
We evaluate their outcomes at both the test-target and test-case
levels and analyze failure patterns among unsuccessful generated tests.

\subsubsection{Test-Generation Procedure}
We evaluate each subject using two configurations that share the same model,
initial prompt, database, and test targets. In \emph{one-shot LLM
generation}, the model receives the target SQL artifact and test-generation
prompt and generates one tSQLt test suite for each \textbf{test target}
(i.e., the SQL routine under test).
This configuration measures what a single model response can achieve.

In \emph{agent-based generation}, the same initial suite is installed and
executed. However, the process continues after this initial execution, using observed failures and diagnostic evidence to guide subsequent refinement rounds.
The agent may apply targeted strategies, including dependency-oriented and general refinement, to repair the generated tests and then execute the revised suite again.
This configuration
allows us to assess the additional benefit of execution-guided refinement
over the one-shot response.


\subsubsection{Evaluation Measures}
We report outcomes at both the test-case and test-target levels.
At the test-target level, we report \textbf{test targets covered},
defined as the number and percentage of test targets with at least one successful test.
This indicates whether a configuration produces at least one installable,
executable, and passing test that covers part of the test target.

At the test-case level, a \textbf{pre-execution failure} occurs when a generated test
case (i.e., a test procedure) cannot be installed before tSQLt execution.
For generated tests that reach tSQLt execution, \textbf{executed test cases}
denotes the number of test cases that tSQLt attempts to run.
These executed cases fall into three outcomes: \textbf{success}, \textbf{failure}, and \textbf{error}.
To measure overall test-generation quality, \textbf{pass rate} is the
percentage of all generated test cases that succeed.


\subsubsection{Failure-Mechanism Analysis}
To understand why generated tests are unsuccessful, we analyze the error messages of all unsuccessful tests from the four open-source subjects. We reuse the keyword-based failure classifier originally developed for the agent’s repair process.
Its failure categories were iteratively derived from error messages observed during test generation for Company A. The first and sixth authors developed these categories during the development of the agent, with the sixth author contributing industry expertise.

For this failure-mechanism analysis, we group the classifier’s fine-grained categories into nine reporting families: SQL syntax and compilation errors, test-framework API misuse, dependency and identifier resolution errors, setup-data construction errors, behavioral oracle mismatches, transaction and test-isolation errors, unsupported environment operations, generated-object lifecycle conflicts, and other failures. The classifier covers 91.6\% of one-shot failures and 92.4\% of agent-final failures, with unmatched cases retained as other failures.
The failure families and keywords are provided in Appendix \ref{append:rq1-failure-keywords} in our replication package.
\label{sec:RQ1-failure-analysis}
\begin{table*}[!bt]
    \centering
    \scriptsize
    \setlength{\tabcolsep}{3pt}
    \caption{One-shot and agent-based test-generation outcomes on the SQL
    subjects. Pass rate is the number of successful tests divided by all
    generated tests, including pre-execution failures.}
    \vspace{-0.4cm}
    \label{tab:rq1-results}
    \begin{tabular}{@{}llrrrrrrr@{}}
        \toprule
        Subject & Configuration & Pre-execution failures & Executed test cases & Success & Failure & Error & Pass rate & Test targets covered \\
        \midrule
        TPC-H & One-shot & 27 & 105 & 88 & 15 & 2 & 66.7\% & 21/22 (95.5\%) \\
              & Agent & 3 & 129 & 121 & 7 & 1 & 91.7\% & 22/22 (100.0\%) \\
              \midrule
        TPC-DS & One-shot & 123 & 439 & 342 & 80 & 17 & 60.9\% & 89/103 (86.4\%) \\
               & Agent & 5 & 555 & 497 & 41 & 17 & 88.8\% & 98/103 (95.1\%) \\
               \midrule
        BEAVER & One-shot & 421 & 755 & 529 & 82 & 144 & 45.0\% & 153/209 (73.2\%) \\
               & Agent & 178 & 987 & 769 & 63 & 155 & 66.0\% & 175/209 (83.7\%) \\
               \midrule
        WWI & One-shot & 181 & 419 & 277 & 55 & 87 & 46.2\% & 88/147 (59.9\%) \\
            & Agent & 121 & 472 & 375 & 22 & 75 & 63.2\% & 99/147 (67.3\%) \\
        \midrule
        Open-source & One-shot & 752 & 1,718 & 1,236 & 232 & 250 & 50.0\% & 351/481 (73.0\%) \\
                          & Agent & 307 & 2,143 & 1,762 & 133 & 248 & 71.9\% & 394/481 (81.9\%) \\
        \midrule
        Company A & One-shot & 94 & 333 & 103 & 37 & 193 & 24.1\% & 34/100 (34.0\%) \\
                  & Agent & 32 & 398 & 222 & 25 & 151 & 51.6\% & 58/100 (58.0\%) \\
        \bottomrule
    \end{tabular}
\end{table*}



\subsection{Results}


\textbf{One-shot generation covers 73.0\% of open-source test targets, but only
50.0\% of generated test cases succeed.}
As shown in Table~\ref{tab:rq1-results}, one-shot generation covers 351 of 481
test targets (73.0\%), while 1,236 of 2,470 generated test cases succeed
(50.0\%). Across projects, target coverage ranges from 59.9\% to 95.5\%, and
test-case pass rates from 45.0\% to 66.7\%. \textit{SQL syntax and compilation
errors} form the largest failure family in all four projects, accounting for
41.5--56.8\% of unsuccessful cases. Secondary failure patterns vary:
\textit{behavioral oracle mismatches} are prominent in TPC-H and TPC-DS, whereas
BEAVER and WWI exhibit broader mixtures of \textit{dependency and identifier
resolution errors}, \textit{transaction and test-isolation errors},
\textit{behavioral oracle mismatches}, and \textit{other failures}.

\textbf{Execution-guided refinement improves test reliability more substantially
than target coverage.}
Across the open-source projects, refinement increases covered targets from 351
to 394 (73.0\% to 81.9\%) and successful test cases from 1,236 to 1,762
(50.0\% to 71.9\%). Both measures improve for every project. At the target level, 52
previously uncovered targets become covered, while nine lose coverage, yielding
a net gain of 43. The larger gain in test-case pass rate indicates that much of
the benefit comes from improving tests for already-covered targets, rather than
only reaching new targets.

\textbf{Most of the improvement comes from eliminating pre-execution failures,
particularly SQL syntax and compilation errors.}
Pre-execution failures decrease by 59.2\% (752 to 307), accounting for 81.5\%
of the overall reduction in unsuccessful tests, while executed tests increase
by 24.7\% (1,718 to 2,143). Among executed tests, assertion failures decrease
from 13.5\% to 6.2\%, and runtime errors from 14.6\% to 11.6\%.

The largest reduction occurs in \textit{SQL syntax and compilation errors}, which
decrease by 58.9\% (615 to 253) and account for 66.3\% of the overall
reduction in unsuccessful tests. Other notable reductions occur in
\textit{behavioral oracle mismatches} (64 cases), \textit{other failures} (57),
and \textit{dependency and identifier resolution errors} (53). Thus, the agent’s
improvement is concentrated in SQL syntax and compilation errors, whose
diagnostics, in our experience, often provide direct guidance for repair. In
contrast, transaction and test-isolation errors, test-framework API misuse,
and dependency and identifier resolution errors typically require additional
contextual information beyond the error message, such as documentation or
dependencies.

\textbf{After refinement, the remaining failures are concentrated in four families that respond
unevenly to refinement.}
Among the 688 unsuccessful cases after refinement, \textit{SQL syntax and
compilation errors} remain the largest family (36.8\%), followed by
\textit{transaction and test-isolation errors} (18.0\%), \textit{behavioral oracle
mismatches} (17.6\%), and \textit{dependency and identifier resolution errors}
(16.6\%). Together, they account for 89.0\% of the remaining failures.
Residual profiles vary across projects: \textit{behavioral oracle mismatches} are
more prominent in TPC-H and TPC-DS, whereas BEAVER and WWI retain broader
mixtures led by \textit{SQL syntax and compilation errors}. Refinement therefore does
not affect all failure families uniformly: SQL syntax and compilation errors
decline substantially, transaction and test-isolation errors change little, and
\textit{test-framework API misuse} increases from eight to 15 cases.

\textbf{The industrial subject shows substantial gains from refinement, while
a considerable gap with the open-source projects remains.}
For Company A, refinement increases target coverage from 34.0\% to 58.0\%
(34 to 58 targets) and test-case pass rate from 24.1\% to 51.6\%. Compared
with the combined results across the four open-source projects, the gap narrows
from 39.0 to 23.9 percentage points in target coverage and from 25.9 to 20.3
points in test-case pass rate. Thus,
execution-guided refinement benefits the industrial
subject, but a considerable performance gap remains.

\begin{tcolorbox}
\textbf{\textit{Answer to RQ1}:}
One-shot generation covers most open-source test targets but remains limited at
the test-case level. Execution-guided refinement improves both target coverage
and test-case reliability, largely by reducing SQL syntax and compilation
errors, while other failure types remain challenging. Similar improvements
are observed on Company A, though substantial challenges remain.
\end{tcolorbox}

\section{SQL Test Generation Challenges}
\label{sec:RQ2}

In this section, we answer: \textbf{RQ2: What challenges do LLMs face when generating SQL tests?}


\subsection{Motivation}

RQ1 shows that automated SQL test generation is more difficult in the industrial setting, i.e., Company A, than on the selected open-source projects. This performance gap suggests that industrial SQL routines involve challenges that are not fully captured by existing open-source projects.
RQ2 therefore investigates what makes industrial SQL routines difficult to test automatically and whether these challenges are represented in open-source SQL projects. Understanding these differences is important for interpreting current evaluation results and for constructing benchmarks that better reflect industrial testing scenarios.
To support this investigation, RQ2 characterizes these challenges through a taxonomy and examines their presence in the selected open-source projects.

\subsection{Approach}

\subsubsection{Analysis Subjects}

The unit of analysis in RQ2 is a stored procedure or function sampled from Company A as described in the study setup.
This RQ focuses on unsuccessful industrial routines, defined as those with \textbf{pre-execution failure}, \textbf{test failure}, or \textbf{test error} outcomes in RQ1. The analysis covers all 61 unsuccessful Company A routines in the final agent evaluation (13 functions and 48 stored procedures). 

\subsubsection{Manual Taxonomy Derivation}

We derive the RQ2 taxonomy by tracing each unsuccessful industrial case from an observed failure to an underlying routine characteristic. The analysis draws on three sources: 1) manual inspection of Company A routines, 2) generated SQL tests and execution logs, and 3) prior literature on SQL testing and database routine analysis \cite{Kossmann2022DBDependency, LiuDFPTF24DBConstraint, ghelli2008DBsideEffects, Berenson1995DBIsolation, gould2004DBDynamic, abdul2020sptesting, gobert2023bestsqlsurvey}. For each case, we identify the immediate cause and the underlying routine or execution-context characteristic, then group recurring characteristics into higher-level challenge families. These characteristics may arise from the routine itself or from execution conditions required for successful testing, such as database state, object availability, or isolation.

This process separates observed failures from the taxonomy itself. Failures serve as evidence of the underlying characteristics that make a routine difficult to test automatically. For example, a \sqlid{FakeTable} object-resolution failure is not treated as a challenge category itself. Instead, it signals that the generated test failed to reconstruct a required database object dependency. We classify this dependency into a challenge family only after inspecting the target routine and execution context.
It is worth noting that generated T-SQL syntax errors and unavailable or
incorrect testing-framework APIs are excluded from the
routine-characteristic taxonomy.

Following prior studies \cite{chen2025understanding, wang2025defects4log}, the first author conducted the initial artifact analysis and derived a preliminary taxonomy. The fourth author reviewed and refined it, with disagreements resolved through discussion.

\subsection{SQL Test-Generation Challenge Taxonomy}

Table~\ref{tab:rq2-challenge-taxonomy} summarizes the six families and their characteristics. Detailed definitions and additional examples are
provided in Appendix~\ref{appd:challenge-taxonomy} in our replication package.



\begin{table*}[!htbp]
\centering
\scriptsize
\setlength{\tabcolsep}{4pt}
\caption{SQL test-generation challenge taxonomy.}
    \vspace{-0.4cm}

\label{tab:rq2-challenge-taxonomy}
\begin{tabular}{@{}p{0.07\textwidth}p{0.89\textwidth}@{}}
\toprule
    Family & Challenge characteristic and definition \\
    \midrule

    HD
    & \textbf{Nested Routine Calls (NR):} Required behavior is delegated to one or more nested routines. \\
    & \textbf{Object/Dependency Identity (ODI):} Correct execution depends on the identity or role of a specific object, type, or dependency. \\
    & \textbf{Invocation Constraints (IC):} Legal invocation depends on non-local value relationships, value domains, or exact callee signatures. \\
    \midrule
    SD
    & \textbf{Data-Changing Behavior (DCS):} The routine directly mutates persistent database state. \\
    & \textbf{Constraint-Sensitive State (CSS):} Required pre-state is subject to schema constraints, dependencies, or legal-mutability requirements. \\
    & \textbf{State Transitions (STC):} Correct behavior depends on a required relation between pre-state and post-state. \\
    \midrule
    RC
    & \textbf{Temporary Tables (TT):} Execution depends on session-scoped intermediate tables created and consumed at runtime. \\
    & \textbf{Dynamic SQL and Identifiers (DSI):} Runtime values determine executable SQL text, identifiers, filters, or object references. \\
    & \textbf{Runtime Shapes (RRS):} Runtime conditions determine the schema of an intermediate object or returned relation. \\
    \midrule
    TI
    & \textbf{Transaction Control (ETC):} The routine controls transaction boundaries that can interact with the transaction maintained by the test harness. \\
    & \textbf{Isolation Barriers (SIB):} Enforced schema dependencies prevent objects from being safely replaced, renamed, or faked for isolated execution. \\
    \midrule
    EC
    & \textbf{Cross-Database Dependencies (CDR):} Execution depends on objects outside the current database. \\
    & \textbf{Configuration Dependence (CDB):} Control flow or behavior depends on configuration rows or flags. \\
    & \textbf{Environment-Specific Object Availability (EOA):} Required object identities or availability vary across deployment environments. \\
    & \textbf{Metadata/Session Context (MSS):} Behavior depends on database, server, or session metadata or settings. \\
    \midrule
    BO
    & \textbf{Indirect Effects (IE):} Relevant behavior is observable through a separate persistent effect rather than only through the routine's direct result. \\
    & \textbf{Multi-Step Outcomes (MOC):} Correctness depends on a sequence of externally observable calls or state changes. \\
    & \textbf{Representation-Sensitive Outputs (RSO):} Correctness depends on representation details such as ordering, structured text, whitespace, truncation, collation, or NULL semantics. \\
    \bottomrule
\end{tabular}

\end{table*}

\noindent\textbf{Hidden Dependencies (HD).}
HD captures unsuccessful outcomes caused by dependencies that are required by the target routine but are not directly visible in its local code (i.e., routine definition).
These dependencies may come from nested routines (NR), reliance on a specific object or type identity (ODI), or invocation constraints that are not apparent from the target’s immediate parameter list (IC).
As a result, a routine with
these characteristics may receive syntactically valid test inputs
but still produce an unsuccessful outcome because part of its required
dependency context is missing or incorrectly reconstructed.

\noindent\textbf{Stateful Data and Side Effects (SD).}
SD captures unsuccessful outcomes caused by persistent database state that
must be validly constructed, mutated, or transitioned for the target behavior
to occur.
Relevant characteristics include direct data-changing behavior
(DCS), pre-state constrained by schema or data dependencies (CSS), and
behavior defined by a required transition between pre-state and post-state
(STC).
Routines with these characteristics may be tested unsuccessfully when
the generated setup violates database constraints, misses prerequisite state,
or does not establish the state needed to exercise the intended mutation
or transition.

\noindent\textbf{Runtime-Constructed Context (RC).}
RC captures unsuccessful outcomes caused by execution context that is determined only after the routine begins executing.
The routine may construct
and consume temporary tables (TT), assemble dynamic SQL or identifiers from
runtime values (DSI), or expose intermediate or result schemas that depend on
runtime conditions (RRS).
For routines with these characteristics, a generated test may rely only on statically visible objects and shapes. It may therefore miss objects, statements, identifiers, or result shapes determined at runtime, leading to an incomplete execution context or incorrect expectations about the test result.

\noindent\textbf{Transaction and Test-Isolation Interaction (TI).}
TI captures unsuccessful outcomes that arise from interactions between the
target routine and the isolation mechanisms of the test harness (provided by tSQLt).
A routine may explicitly control transactions in a way that interferes with a harness-owned
transaction (ETC), or depend on schema relationships that prevent required
objects from being replaced or faked during isolated execution (SIB).
Such a routine may behave correctly in its normal execution environment. Its generated test may be unsuccessful because the routine’s own transaction or object-handling behavior conflicts with the isolation and cleanup mechanisms of the test harness. For example, testing a branch that rolls back a transaction may interfere with the test harness’s transaction state, setup, or cleanup.

\noindent\textbf{Environment-Coupled Logic (EC).}
EC captures unsuccessful outcomes caused by assumptions supplied by the
execution or deployment environment, rather than by the isolated routine alone.
These assumptions may involve objects in another database (CDR), configuration
state that controls behavior (CDB), deployment-specific object identities or
availability (EOA), or database, server, and session context observed by the
routine (MSS).
A routine with these characteristics may therefore have an
unsuccessful generated-test outcome even when its local setup is correct,
because the required external object, configuration, or execution
context is absent or differs from that assumed by the routine.

\noindent\textbf{Non-Trivial Behavioral Oracle (BO).}
BO captures unsuccessful outcomes in which successful execution alone does not
provide a sufficient oracle for the intended behavior.
Correctness may need to
be observed through an indirect persistent effect (IE), through the joint
outcome of multiple externally visible operations (MOC), or through
representation-sensitive output semantics (RSO).
For routines with these characteristics, the generated test may execute the target successfully but still produce an unsuccessful outcome. This can happen because the test checks the wrong observation, verifies only part of the behavioral contract, or compares the result using an inappropriate representation.

\subsubsection{Illustrative Case 1: State requirement in a nested call}
\begin{figure}[!t]
\centering
\includegraphics[width=0.95\textwidth]{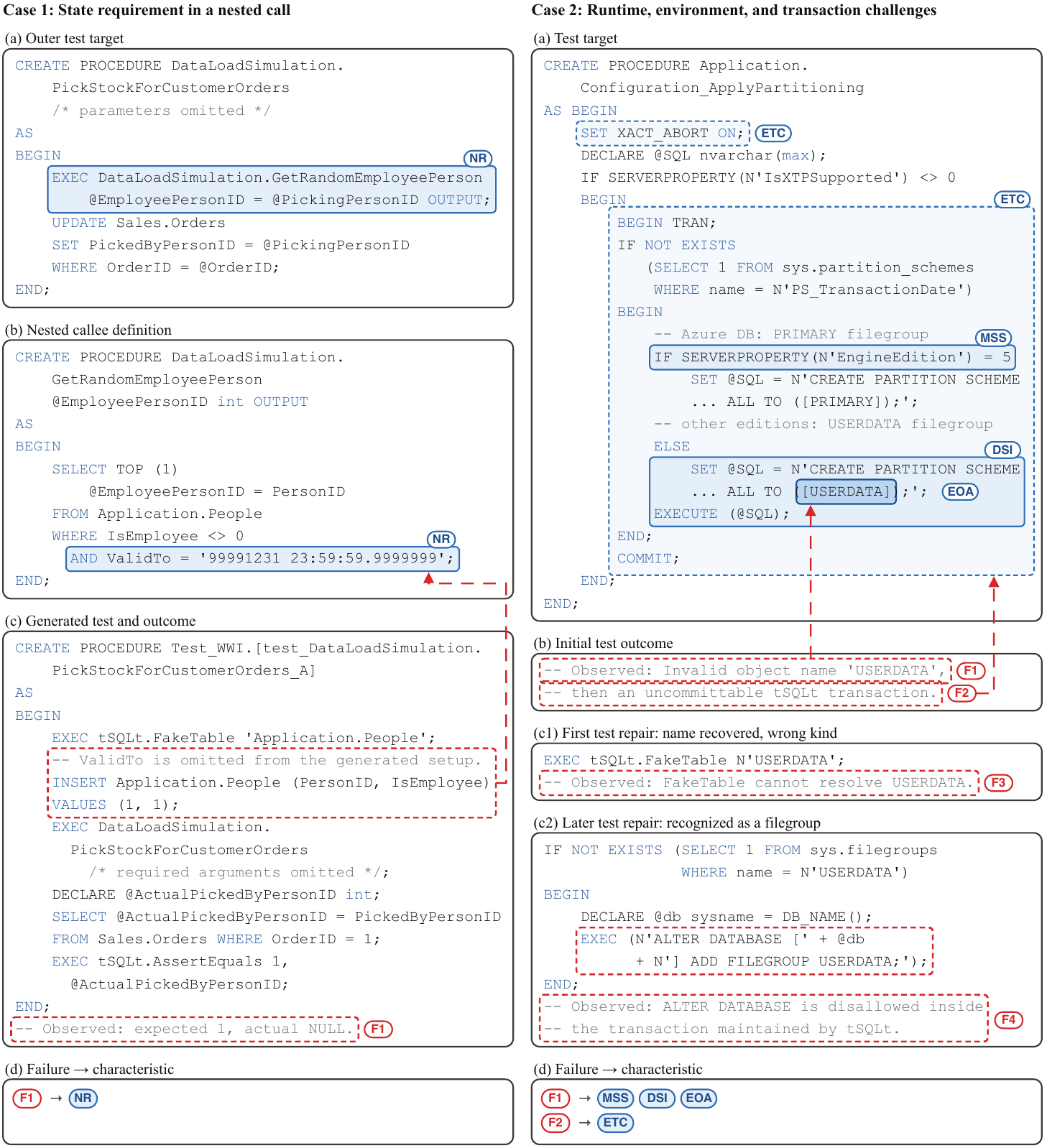}
\caption{Two illustrative cases.
\textbf{Case 1}: \textbf{a.} The outer test target. \textbf{b.} The nested callee it invokes. \textbf{c.} The generated test and its observed outcome.
\textbf{Case 2}: \textbf{a.} The test target. \textbf{b.} The initial test outcome. \textbf{c1}, \textbf{c2.} Successive generated test repairs. \textbf{d.} Each failure (F) and the routine characteristics that explain it.
Blue highlights mark these characteristics; red dashed boxes and arrows trace each failure back to them. NR, nested routine calls; MSS, metadata/session context; DSI, dynamic SQL and identifiers; EOA, environment-specific object availability; ETC, transaction control.}
\label{fig:sql-challenge-cases}
\end{figure}

The left panel in Fig.~\ref{fig:sql-challenge-cases} shows how a nested routine
can introduce a state requirement that causes a generated test to fail.
In Fig.~\ref{fig:sql-challenge-cases}~(c), the generated test inserts a row into \sqlid{Application.People}, and invokes the test target in Fig.~\ref{fig:sql-challenge-cases}~(a).
The test expects the target to store this employee identifier in the
\sqlid{PickedByPersonID} column of \sqlid{Sales.Orders}. However, the assertion outcome in Fig.~\ref{fig:sql-challenge-cases}~(c)
reports expected \sqlid{1} but actual \sqlid{NULL}.

Tracing the test target to its callee in Fig.~\ref{fig:sql-challenge-cases}~(b) reveals the cause. 
The target gets \sqlid{@PickingPersonID} by calling \sqlid{GetRandomEmployeePerson}, whose query
selects employee rows satisfying
both \sqlid{IsEmployee <> 0} and \sqlid{ValidTo = `99991231 23:59:59.9999999'}.
However, the test setup in Fig.~\ref{fig:sql-challenge-cases}~(c) omits \sqlid{ValidTo}, leaving it \sqlid{NULL}. 
Therefore, the inserted row is not selected, 
\sqlid{@PickingPersonID} remains unassigned, and \sqlid{PickedByPersonID} remains \sqlid{NULL}.
As summarized in Fig.~\ref{fig:sql-challenge-cases}~(d), this
failure is attributed to Nested Routine Calls (NR), since valid test generation must follow the
nested call to recover its supporting-state requirement.
NR is classified under Hidden Dependencies (HD) because this required setup
condition is absent from the outer routine's definition and appears only in its nested dependency.

\subsubsection{Illustrative Case 2: Runtime, environment, and transaction challenges}
The right panel in Fig.~\ref{fig:sql-challenge-cases} shows how multiple
routine characteristics jointly affect generated tests. The initial test in
Fig.~\ref{fig:sql-challenge-cases}~(b) reports
\sqlid{Invalid object name `USERDATA'} (failure F1) and a subsequent rollback failure
(F2), both traced to the execution path in Fig.~\ref{fig:sql-challenge-cases}~(a).

For F1, the test target in Fig.~\ref{fig:sql-challenge-cases}~(a) checks
\sqlid{SERVERPROPERTY(`EngineEdition')}, which selects the non-Azure branch.
This branch dynamically executes a \sqlid{CREATE PARTITION SCHEME} statement
that requires \sqlid{USERDATA} to be an existing filegroup. Because this
filegroup is absent from the test database, the statement fails during execution.
As summarized in Fig.~\ref{fig:sql-challenge-cases}~(d), F1 exposes three characteristics.
Metadata/Session Context (MSS) captures the server metadata that determines the executed branch.
Environment-Specific Object Availability (EOA) captures the unavailable
filegroup required along that branch. Dynamic SQL and Identifiers (DSI) captures statements constructed at runtime, where the test must identify the referenced database object and understand its role.
MSS and EOA fall under Environment-Coupled Logic (EC), while DSI falls under
Runtime-Constructed Context (RC).

Failure F2 is a secondary execution outcome caused by the target's transaction
handling. In Fig.~\ref{fig:sql-challenge-cases}~(a), the test target enables \sqlid{XACT\_ABORT} at first and opens a transaction inside the transaction maintained by tSQLt.
Once F1 occurs, the transaction becomes uncommittable, preventing the test harness from rolling back to its savepoint during normal test cleanup.
So F2 is attributed to Explicit Transaction Control (ETC) under Transaction and
Test-Isolation Interaction (TI).

The repair attempts in Fig.~\ref{fig:sql-challenge-cases}~(c1) and~(c2)
show that test errors may arise from incorrect test code rather than
from a new characteristic. In Fig.~\ref{fig:sql-challenge-cases}~(c1), the
generated test incorrectly treats a filegroup \sqlid{USERDATA} as a table and passes it to
\sqlid{tSQLt.FakeTable}, causing failure F3 before the target is invoked.
In Fig.~\ref{fig:sql-challenge-cases}~(c2), a later repair correctly treats
\sqlid{USERDATA} as a filegroup and attempts to create it. This leads to failure F4,
because \sqlid{ALTER DATABASE} cannot execute inside the transaction maintained
by tSQLt. The repair therefore exposes a conflict between reconstructing the
required environment and the test harness's isolation constraints.
Successful testing must also ensure that the required environment can be established within the test harness's execution constraints.

\subsection{Static Challenge Signals in Open-Source Projects}
Due to confidentiality restrictions, we report only the cases corresponding to the challenges shown in the four open-source projects.
We examine the six challenge families in these projects using the same static analysis rules across all projects. The rules, provided in our replication package, offer an approximate view of challenge prevalence and may not capture challenges that lack detectable static signals.
All routines in the three query-derived projects (TPC-H, TPC-DS, and BEAVER) exhibit hidden-dependency (HD) signals through their schema-object dependencies, while no signals from the other five challenge families are detected. In contrast, WWI exhibits signals from all six families. HD (87.1\%) and SD (59.9\%) are the most prevalent, followed by RC (20.4\%), TI (12.9\%), EC (10.2\%), and BO (4.1\%). Overall, WWI exhibits a substantially broader range of detectable challenge families than the query-derived projects.

\begin{tcolorbox}
\textbf{\textit{Answer to RQ2}:}
We identify six challenge families in unsuccessful industrial routines: Hidden
Dependencies, Stateful Data and Side Effects, Runtime-Constructed Context,
Transaction and Test-Isolation Interaction, Environment-Coupled Logic, and
Non-Trivial Behavioral Oracle. The performance gap observed in RQ1 reflects
the need to reconstruct richer execution context, e.g., required database state, database-object and routine dependencies, execution conditions, and complex behavioral contracts. These characteristics are underrepresented in the query-based benchmarks.
\end{tcolorbox}

\section{Constructing Realistic SQL Testing Benchmarks}
\label{sec:RQ3}
In this section, we answer: \textbf{RQ3: How can we build a more realistic
benchmark for LLM-generated SQL tests?}
\label{sec:RQ3}

\subsection{Motivation}

RQ2 identifies six families of routine-level characteristics associated with
unsuccessful industrial SQL test generation.
We observe that these characteristics are weakly represented in the selected
open-source subjects, since they were not designed to evaluate test generation.
Consequently, evaluating on these subjects alone is insufficient to reveal the
practical challenges posed by these routine-level characteristics.

Therefore, RQ3 turns the RQ2 taxonomy into a taxonomy-guided benchmark. Rather than generating arbitrarily harder SQL, we create executable seed--variant pairs with balanced coverage of taxonomy categories, each with a known and validated dominant mechanism. This enables controlled coverage and comparison across characteristics in taxonomy.

\subsection{Taxonomy-Guided Benchmark Construction}

\begin{figure*}[!tb]
    \centering
    \vspace{-0.8em}
    \includegraphics[width=0.98\linewidth]{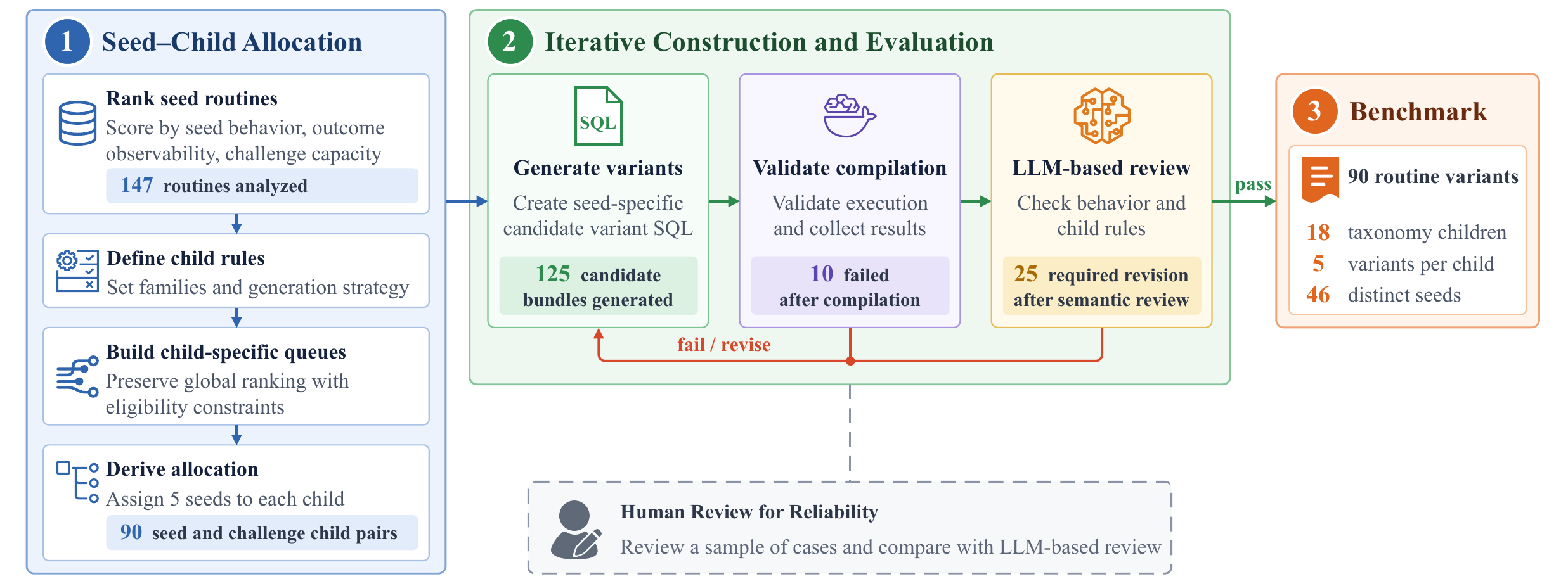}
    \vspace{-1.2em}
    \caption{Taxonomy-guided BenchWWI construction workflow.}
    \vspace{-0.6em}
    \label{fig:rq3_workflow}
\end{figure*}

Fig.~\ref{fig:rq3_workflow} presents the proposed benchmark-construction workflow.
\emph{Sampling and allocation} converts the original WWI routines into a
balanced set of frozen seed--child pairs.
\emph{Routine variant construction} converts each pair into an executable routine variant, together with its associated helper, according to a designated child category in the taxonomy.
\emph{Quality assurance} combines automatic compilation validation, LLM-based review, and human review
before a routine variant and its associated helper enter the released benchmark. 


We leverage WWI as the benchmark subject because it provides native SQL Server stored procedures and functions in a reproducible open-source environment. 
Although instantiated on WWI, the construction method is benchmark-agnostic and can be applied to other 
SQL projects. Implementation details and the resulting benchmark are provided in our replication package.

\subsubsection{Sampling and Allocation}

To sample seed routines that provide balanced coverage of the taxonomy, rather than reflecting population prevalence, we adopt purposive sampling instead of simple random sampling~\cite{baltes2022sampling}.
Candidate seed routines are ranked using static characteristics~\cite{Chekam2020SelectingMutantsStatic}, as structurally richer routines are more likely to support taxonomy-guided augmentation.

The benchmark covers all 18 child categories across six challenge families (cf. Section~\ref{sec:RQ2}), with five variants per category, resulting in a 90-instance benchmark. Five variants per category is a choice to provide sufficient diversity across different contexts while keeping augmentation and human review manageable. It is consistent with prior benchmark construction practices, which favor a small number of diverse, manually validated cases over exhaustive generation~\cite{DBLP:conf/vldb/VieiraM03, khanfir2023ibir,fabbri2020template}. 

\myparagraph{Rank Seed Routines}
We first perform deterministic static analysis on all 147 
routines and assign three scores, each ranging from 0 to 5: outcome observability ($O$), preservable seed behavior ($B$), and challenge-bearing capacity ($C$). These scores rank general seed routine quality.
Specifically, the static analysis parses each routine definition to extract structural characteristics, including its parameters, statements, database operations, control-flow constructs, and side effects.

\begin{itemize}[leftmargin=1.5em]

    \item \textbf{Outcome observability ($O$).} Rewards execution outcomes and
    effects that can be observed under controlled testing. These outcomes and effects can be
    used to define a deterministic test oracle~\cite{hossain2025togll} for checking whether the observed behavior matches the expected behavior, such as return values, result sets, state changes,
    and controlled transaction or error paths.
    This dimension reflects the role of output and database state observability
    in testing database business code~\cite{chays2000framework}.
    
    \item \textbf{Preservable seed behavior ($B$).} Rewards evidence that a seed
    routine contains explicit, non-trivial behavior that can be preserved in an
    augmented variant.
    Such behavior may include the use of parameters, multiple statements, 
    data access or modification, calls to other routines, and error-handling logic.
    Following mutation testing's use of controlled program
    transformations~\cite{petrovic2022mutation}, this score favors seeds whose
    original behavior can remain identifiable after augmentation.

    \item \textbf{Challenge-bearing capacity ($C$).} Rewards structural capacity
    for taxonomy-guided augmentation while retaining the seed behavior, including
    the presence and diversity of challenge families in the routine, dependency richness, state-changing or
    runtime-constructed behavior, and expicit transaction or error-handling
    control flow.
    This dimension operationalizes the challenge characteristics identified in
    RQ2 (Section~\ref{sec:RQ2}).

\end{itemize}

The three scores are combined into an overall seed-quality score,
$Q = O + B + C$, where $0 \leq Q \leq 15$.
We decreasingly order the 147 routines by a sequential metric comparison: $Q$, $\min(O, B, C)$, $O$, $B$, and $C$. This order first favors overall quality,
then avoids candidates with a particularly weak dimension, and finally gives
priority to observability and preservable behavior.
Following artifact selection based on static characteristics~\cite{Chekam2020SelectingMutantsStatic},
we use this fixed ordering in the later child queues.

\myparagraph{Build Candidate Queues for Each Child}
For each of the eighteen children, we derive a child-specific candidate queue from the global seed ranking, preserving the overall seed-quality order while applying procedure/function applicability criteria.
Some challenge children are restricted to stored procedures because they require side effects that functions cannot express.
These ranked child-specific queues serve as the input to the constrained allocation described next.

\myparagraph{Run Constrained Allocation}
The allocation takes the eighteen ranked child-specific candidate queues as input, together with the child-to-family mapping. We traverse the children in a fixed order and, for each child, scan its candidate queue from highest to lowest rank. A candidate seed is selected if it has not already been used within the same family and has been assigned to fewer than two children overall.
The procedure produces 90 seed--child pairs in total. By construction, each child receives five distinct seed routines, each seed is reused by at most two children, and any reuse occurs only across different families. The complete allocation algorithm is provided in the Appendix \ref{appd:rq3-algorithm} in our replication package.

\subsubsection{Routine Variant Construction}
We present LLM setting and variant generation process.

\myparagraph{LLM Setting} 
To reflect the current state of the art, all experiments in our benchmark construction were conducted using the latest available model, GPT-5.6-sol, accessed via the Azure OpenAI API. The reasoning effort was configured as \texttt{medium}. All remaining model settings were left at their default values.

\myparagraph{Generate Variants}
Given a seed--child pair, we use the LLM to augment the seed with the
allocated child characteristic. The prompt is constructed using a fixed template
and the specific details of the seed and child, including the original seed SQL,
the target child name, its augmentation strategy and boundary, and the definitions of referenced objects (e.g., tables and routines).

The instructions impose two requirements on the transformation. 
First, the variant should preserve the seed’s core behavior, including its parameters and results where feasible, so that the original routine remains recognizable despite the augmentation. 
Second, the variant must introduce the mechanism specified by the allocated child 
and remain within that child’s defined boundary.
The prompt then asks the model to produce the resulting variant, together with any helper definitions required by the child mechanism.
The prompt template is provided in Appendix \ref{append:rq3-gen-variants-prompt} in our replication package.

\subsubsection{Quality Assurance}
This process involves compilation validation, LLM-based review, and human review.

\myparagraph{Validate Compilation}
Before generation, a Docker container is initialized with the complete WWI schema.
Automatic compilation validation checks whether each generated SQL variant and its helper can be compiled and installed in the benchmark database.
On failure, the SQL Server error and failing artifacts are fed back to the LLM for repair while preserving the same seed, allocated child, augmentation strategy, and boundary.
This generation-and-validation loop continues until validation succeeds or the pair is marked as a generation failure.

\myparagraph{LLM-Based Review}
After compilation validation, we use GPT-5.6-sol as an LLM judge for
semantic quality assessment, following its growing adoption in natural
language and software engineering and its demonstrated correlation with
human judgments \cite{liu2023NLGEval,alebachew2026beyond,wang2025can,
Weiyue2026LLMGradingScale}.
We adopt the vanilla evaluation strategy (single-pass inference),
which provides competitive performance with strong judge LLMs at low
inference cost~\cite{wang2025can}.

The judge evaluates each variant on two 0-5 dimensions~\cite{Weiyue2026LLMGradingScale}:
\emph{Seed Behavior Preservation} and \emph{Challenge Injection
Effectiveness}, and checks \emph{Child Boundary Respect} as a boolean criterion.
A variant is accepted only if it scores at least 4 on both dimensions
and passes the boundary check. A score of 4 indicates satisfying the
core criterion with only minor limitations \cite{DBLP:conf/acl/YanZZZLWDCWH26}.
Otherwise, the variant is rejected or, when a focused repair is
feasible, revised by the LLM and passed through the quality-assurance
pipeline again.
The evaluation prompt and criteria are provided in Appendix \ref{append:rq3-AIreview-prompt} in our replication package.

To validate the reliability of the LLM-based evaluation, we conducted
a human review of all cases from two families: Non-Trivial Behavioral
Oracle (BO), whose cases were mostly initially accepted, and
Environment-Coupled Logic (EC), whose cases required more revisions. 
Two human annotators independently reviewed the 35 variants and agreed on 33 review decisions (\emph{keep}, \emph{revise}, or \emph{reject}), yielding 94.3\% inter-annotator agreement.
After resolving disagreements, 34 of the 35 variants were accepted. The remaining variant had a minor seed-behavior deviation but was still valid for the intended benchmark challenge and was retained unchanged.

\subsection{Benchmark Construction Results}

As shown in Fig.~\ref{fig:rq3_workflow}, the construction process analyzed
147 WWI routines and produced a balanced allocation covering all six
challenge families and 18 child categories. Each child was assigned five
different seeds, yielding 90 frozen seed--child pairs drawn from 46 distinct
seed routines. A failed candidate did not cause its allocation to be discarded
or reassigned. Instead, it returned to variant construction with diagnostic
feedback while retaining the same seed and target child category.

The 90 accepted variants resulted from 125 generation attempts.
Of the 90 pairs, 68 (75.6\%) succeeded on the first attempt, while the remaining 22 required repair, with the most difficult case taking eight attempts. Of the 35 failed attempts, 10 (28.6\%) failed compilation and 25 (71.4\%) failed LLM-based review.
The compilation failures included two syntax errors, three violations of SQL Server constraints (e.g., exceeding the identifier length limit), and five undefined variables or unresolved object references.

The 25 LLM-review failures included 24 \emph{revise} decisions and one \emph{reject}. Among them, 20 fell below the threshold for challenge injection, 18 failed the boundary check, and five fell below the threshold for behavior preservation, with overlap across these criteria.
For example, an Object/Dependency Identity (ODI) candidate preserved the seed behavior ($B=4$) but realized the challenge through runtime object-name checks rather than the fixed dependency required by ODI, resulting in $C=2$ and a boundary failure.
Conversely, the sole \emph{reject} correctly implemented the assigned Multi-Step Outcomes (MOC) challenge ($C=5$ and boundary pass) but omitted key seed behavior ($B=2$). Both were successfully repaired by correcting the deficient dimension while retaining the other aspects of the variant.

\subsection{Test-Generation Evaluation on BenchWWI}

\begin{table*}[!tb]
    \centering
    \footnotesize
    \setlength{\tabcolsep}{5pt}
    \caption{Test-generation outcomes for the six challenge families.}
    \vspace{-0.4cm}
    \label{tab:rq3-agent-families}
    \begin{tabular}{@{}lrrrrr@{}}
        \toprule
        Challenge family & Variants & Pass rate (one-shot) & Pass rate (agent) & Agent gain & Test targets covered (agent) \\
        \midrule
        HD & 15 & 19/49 (38.8\%) & 21/50 (42.0\%) & +3.2 pp & 7/15 (46.7\%) \\
        SD  & 15 & 4/50 (8.0\%) & 13/52 (25.0\%) & +17.0 pp & 5/15 (33.3\%) \\
        RC  & 15 & 4/49 (8.2\%) & 9/47 (19.1\%) & +11.0 pp & 3/15 (20.0\%) \\
        TI & 10 & 0/33 (0.0\%) & 5/35 (14.3\%) & +14.3 pp & 2/10 (20.0\%) \\
        EC & 20 & 7/68 (10.3\%) & 21/68 (30.9\%) & +20.6 pp & 8/20 (40.0\%) \\
        BO & 15 & 0/53 (0.0\%) & 2/50 (4.0\%) & +4.0 pp & 1/15 (6.7\%) \\
        \midrule
        All & 90 & 34/302 (11.3\%) & 71/302 (23.5\%) & +12.3 pp & 26/90 (28.9\%) \\
        \bottomrule
    \end{tabular}
\end{table*}

We next evaluate whether the validated variants expose additional
test-generation difficulty. We run the same LLM-based SQL test-generation
experiments on the 90 routine variants and compare their performance with
their 46 seed routines under both one-shot and agent configurations.
Following RQ1, we measure pass rate 
and test targets covered. 
We also apply the same failure-mechanism analysis 
to unsuccessful variant test cases.

\textbf{The routine variants are significantly more difficult than their
matched seed routines under both configurations.}
One-shot pass rate decreases from 33.0\% on seeds to 11.3\% on variants, and
agent pass rate decreases from 45.9\% to 23.5\%.
The percentage of test targets covered similarly decreases
from 50.0\% to 18.9\% for one-shot and from 58.7\% to 28.9\% for agent.
Wilcoxon signed-rank tests confirm significantly lower pass rates for variants
under both one-shot ($p=0.003$) and agent ($p=0.014$).

\textbf{Variants in the Non-Trivial Behavioral Oracle family have the lowest observed effectiveness,
but pass rates do not differ significantly across challenge families.}
As shown in Table~\ref{tab:rq3-agent-families}, BO has the lowest agent pass
rate (4.0\%) and the fewest test targets covered (6.7\%), followed by TI (14.3\%, 20.0\%)
and RC (19.1\%, 20.0\%), whereas HD has the highest observed pass rate
(42.0\%) and the most test targets covered (46.7\%).
Kruskal--Wallis test on
agent pass rates finds no statistically significant difference
across the six families ($p=0.080$).

\textbf{SQL syntax and compilation errors and test-framework API misuse remain
the dominant failure mechanisms after execution-guided refinement.}
Refinement raises the variant pass rate from 11.3\% to
23.5\%, but SQL syntax and compilation errors and test-framework API misuse
still account for 140/231 (60.6\%) agent failures. In particular, transaction
and test-isolation errors recur across all six challenge families, indicating
that BenchWWI exposes structural and isolation requirements that the agent
often fails to resolve despite iterative refinement based on execution feedback
and access to runtime dependency information and testing-framework
documentation.

\textbf{Observed failure mechanisms are only partially aligned with the
injected challenge families.}
Some expected associations appear in the agent results: transaction and
test-isolation errors affect 20.0\% of TI targets compared with 11.2\% of
other targets. However, other expected associations are absent. For example,
behavioral oracle mismatches affect 6.7\% of BO targets compared with 10.7\%
of other targets.
This limited alignment can be explained by two factors. First, the analysis captures only the first failure exposed by a test. An earlier compilation or isolation failure can therefore mask a later execution or oracle failure.
Second, a family label identifies the injected challenge rather than
exclusively characterizing the routine, which may retain challenges inherited
from its seed. Thus, observed failures reflect both the injected challenge and
the routine's existing structural complexity.

\textbf{BenchWWI reproduces important industrial failure patterns in a more
difficult setting.}
BenchWWI and Company A exhibit similar failure patterns: refinement reduces
pre-execution failures, SQL syntax and compilation errors, and test-framework
API misuse, while test-framework API misuse remains prominent after refinement in both BenchWWI and
Company A (26.0\% and 28.8\%, respectively). In particular, transaction and
test-isolation errors involving tables with enforced dependencies recur in both
settings.
Setup-data construction errors also increase after refinement in both BenchWWI (19 to 24) and
Company A (12 to 30), which is consistent with cases where tests may progress further
after earlier blocking failures are resolved, consequently exposing later setup problems.
However, refinement
yields a smaller pass-rate gain on BenchWWI than on Company A (12.3 versus
27.5 percentage points). This is consistent with BenchWWI's design, where
every variant contains an injected challenge, suggesting that it reproduces
industrial failure patterns in a deliberately more challenging
setting.

\begin{tcolorbox}
\textbf{\textit{Answer to RQ3}:}
We construct BenchWWI with 90 validated SQL routine variants derived from 46
WWI seeds, covering all six RQ2 challenge families. Challenge injection
largely reduces agent effectiveness relative to the seeds while
reproducing recurring industrial failure patterns. Persistent SQL
syntax and compilation errors, together with transaction and test-isolation
errors, show that refinement often cannot resolve the structural and isolation
requirements exposed by the variants.
\end{tcolorbox}

\section{Related Work}
\label{sec:relatedWork}


\myparagraph{LLM-Based Unit-Test Generation and Refinement}
Research on LLM-based unit testing has evolved from direct test
generation toward context-aware, feedback-driven, and increasingly
agentic workflows. TestPilot~\cite{schafer2023empirical}
uses prompting over source-code and API context to generate unit tests
and uses runtime feedback to repair failing tests. Subsequent work
incorporates richer program-analysis and repository context, such as
dependencies, program slices, path constraints, and related code
\cite{wang2024hits,ryan2024symprompt,pan2025aster,yin2025ratester,
zhang2026citywalk}. A broader trend is the
generation--refinement paradigm~\cite{zhang2026llmtestSLR}, in which
tests are iteratively improved using compilation errors, runtime
failures, coverage gaps, or mutation feedback
\cite{lemieux2023codamosa,gu2026testart,pizzorno2025coverup,
konstantinou2025yate,jain2025testforge}. Recent agentic approaches
further structure this process by coordinating test generation,
execution, validation, and repair
\cite{jain2025testforge,chen2025agenttester,chen2025rted}.

Execution is increasingly used to validate LLM-generated tests. 
TestGen-LLM \cite{UnitTest2024Alshahwan} validates generated test improvements
and presents only passing candidates to developers. 
However, evaluations in real-world execution environments show that dependencies, side effects, and edge cases are more challenging than in synthetic tasks \cite{huang2025benchmarkingunittest}. Our work studies this problem
for SQL routines, where test generation and refinement must additionally
account for database schemas, persistent state, and execution context.


\myparagraph{Automated Testing of SQL and Database Software}
Prior research on automated testing of SQL and database software can
be grouped into database-state-aware test generation and DBMS
testing. The former ones recognize database state
as both part of the test input and an observable effect of execution
\cite{chays2000framework}. Symbolic-execution and search-based
techniques subsequently automate the generation of procedure inputs
and database states to exercise target execution paths or queries
\cite{mahmood2016symbolic,abdul2020sptesting,castelein2018search}.
These studies establish control and observation of database state as
fundamental testing concerns, but their generation objectives largely
focus on exercising specific paths or queries.

DBMS testing instead targets faults in the database engine.
ShQveL~\cite{zhong2025testing} combines LLM-generated SQL
with differential testing to detect DBMS bugs.
Besides, practitioner-oriented research identifies recurring
database-testing challenges involving test environments, mocking, and
testing infrastructure, primarily characterizing process- and
infrastructure-level concerns~\cite{gobert2023bestsqlsurvey}.
Our work focuses on whether LLMs can generate executable tests for SQL
routines. We analyze unsuccessful industrial cases to identify
routine-level challenges
and examine their presence in open-source SQL subjects,
bringing observations from industrial routines to publicly available
database software.

\myparagraph{Text-to-SQL Benchmarks}
Text-to-SQL benchmarks evaluate whether models can translate
natural-language questions into executable SQL over a given database.
Early benchmarks progressed from large-scale single-table query
generation in WikiSQL~\cite{zhong2017seq2sql} to complex,
cross-domain, multi-table querying in Spider~\cite{yu2018spider}.
Subsequent benchmarks increasingly examine generalization and
robustness under variations in questions and database schemas
\cite{deng2021spiderrealistic,gan2022spidercg,chang2023drspider}.
More recent benchmarks move toward realistic database settings,
incorporating larger schemas, external or project context, multiple
SQL dialects, and enterprise database environments
\cite{li2023bird,lei2025spider2,beaver2024baile}.
These benchmarks evaluate SQL synthesis from natural-language requests
rather than test generation for existing SQL routines. Testing SQL
routines additionally requires reasoning about database state and
execution context to exercise and validate their behavior. Our benchmark fills this gap by enabling evaluation of SQL routine test-generation techniques under these database-specific requirements.

\section{Threats to Validity}
\label{sec:ThreatsToValidity}
In this section, we discuss threats to the validity of the findings of this paper.

\myparagraph{Construct Validity}
Our metrics may not capture all aspects of SQL test quality. We therefore report both test-target coverage and test-case pass rate to capture complementary aspects of test-generation effectiveness. Our failure-mechanism analysis relies on a finite set of message keywords, but these keywords cover a high proportion of observed error messages, while unmatched cases are retained as other failures. The RQ2 taxonomy may not capture all possible ways of characterizing SQL challenges, so we derive it from multiple sources, including industrial failures, execution logs, and prior SQL-testing literature. For RQ3, we support benchmark transparency and auditability by recording each instance’s target challenge, context, oracle, validation result, and by manually reviewing a sample of instances, which shows high agreement.

\myparagraph{Internal Validity}
Test execution outcomes may be affected by implementation details such as SQL
conversion, schema loading, tSQLt setup, and database cleanup. We reduce this
risk by using a consistent SQL Server/tSQLt environment, separating
pre-execution failures from executed outcomes, and reporting failure families.
Agent behavior may also depend on prompts, repair rules, feedback, and budgets.
We keep these settings consistent across experiments.

\myparagraph{External Validity}
Our findings may not generalize to all SQL projects, dialects, testing tools, or industrial domains. The open-source subjects and Company A provide realistic settings but remain a limited sample, and our focus on SQL Server and tSQLt may require adapting the challenge families to other systems. RQ3 uses WWI as an open-source T-SQL subject with available routines as the basis for benchmark construction. The industry-derived challenge taxonomy can also be used to augment routines from other projects. Finally, test-generation performance may vary across LLMs, as our evaluation uses GPT-OSS, an open-source model also used in our industrial setting due to security and privacy concerns.

\section{Conclusion}
\label{sec:conclusion}
In this paper, we study LLM-based SQL test generation for open-source and
industrial SQL routines. Across four open-source SQL subjects, one-shot
generation achieved a 50.0\% pass rate over 2,470 test cases, and an
agent-based workflow improved the aggregate pass rate to 71.9\% over 2,450
cases. The same workflow improved Company A from 24.1\% over 427 cases to
51.6\% over 430 cases, but the industrial subject remained
harder than the open-source subjects.
Our analysis suggests that this gap comes from routine-level and
execution-context characteristics that are weakly represented in common
open-source SQL projects. We further identified six challenge families and used them
to construct a benchmark for adding validated industrial-style
characteristics to open-source routines.
The resulting BenchWWI contains 90 validated variants derived from 46 WWI
seeds and covers all six challenge families. Compared with the original seeds,
the augmented variants significantly reduce test-generation performance and
expose recurring SQL-construction and test-isolation challenges across all six
families.
Future work can
extend this benchmark across more SQL systems, models, and industrial domains,
and use the taxonomy to design test-generation agents that reason more directly
about dependencies, database state, transactions, and behavioral oracles.

\clearpage
\section*{Data Availability}
The released package for this study is publicly available at \url{https://anonymous.4open.science/r/fse27_sql-7117/}.
\bibliographystyle{ACM-Reference-Format}
\bibliography{main}

@String{Computing = "Computing" }

@String{Computer = "{IEEE} Computer" }

@online{tpcH,
  author =       {{Transaction Processing Performance Council}},
  title =        {{TPC-H}},
  url =          {https://www.tpc.org/tpch/},
  lastaccessed = {October 2, 2026},
}

@online{tpcDS,
  author =       {{Transaction Processing Performance Council}},
  title =        {{TPC-DS}},
  url =          {https://www.tpc.org/tpcds/},
  lastaccessed = {October 2, 2026},
}

@online{microsoftWWI,
  author =       {{Microsoft}},
  title =        {{WideWorldImporters}},
  url =          {https://github.com/microsoft/sql-server-samples/tree/master/samples/databases/wide-world-importers/wwi-ssdt},
  lastaccessed = {October 2, 2026},
}

@online{chen2025beaverRepo,
  author =       {Chen, Peter Baile and Yang, Devin and Li, Weiyue and Wenz, Fabian and Zhang, Yi and Tatbul, Nesime and Cafarella, Michael and Demiralp, {\c{C}}a{\u{g}}atay and Stonebraker, Michael},
  title =        {{BEAVER}: An enterprise benchmark for {Text-to-SQL}},
  url =          {https://beaverbench.github.io/},
  lastaccessed = {October 2, 2026},
}

@online{tsqlt,
  author =       {{tSQLt}},
  title =        {{tSQLt}: Database unit testing for {SQL Server}},
  url =          {https://tsqlt.org/},
  lastaccessed = {October 2, 2026},
}

@online{redgate,
  author =       {{Red Gate Software Ltd}},
  title =        {{Redgate}: Database {DevOps} tools for {SQL Server}, {Oracle} \& {PostgreSQL}},
  url =          {https://www.red-gate.com/},
  lastaccessed = {October 2, 2026},
}

@online{openaiGptOss120b,
  author =       {{OpenAI}},
  title =        {{gpt-oss-120b}},
  url =          {https://huggingface.co/openai/gpt-oss-120b},
  lastaccessed = {October 2, 2026},
}

@online{openaiGptOss,
  author =       {{OpenAI}},
  title =        {{gpt-oss}},
  url =          {https://github.com/openai/gpt-oss},
  lastaccessed = {October 2, 2026},
}

@inproceedings{peyton1993imperative,
  title={Imperative functional programming},
  author={Peyton Jones, Simon L and Wadler, Philip},
  booktitle={Proceedings of the 20th ACM SIGPLAN-SIGACT Symposium on Principles of Programming Languages},
  pages={71--84},
  year={1993},
  url          = {https://doi.org/10.1145/158511.158524},
  doi          = {10.1145/158511.158524},
}

@article{hughes1989functional,
  title={Why functional programming matters},
  author={Hughes, John},
  journal={The computer journal},
  volume={32},
  number={2},
  pages={98--107},
  year={1989},
  url          = {https://doi.org/10.1093/comjnl/32.2.98},
  doi          = {10.1093/COMJNL/32.2.98},
}

@inproceedings{chays2000framework,
  title={A framework for testing database applications},
  author={Chays, David and Dan, Saikat and Frankl, Phyllis G and Vokolos, Filippos I and Weyuker, Elaine J},
  booktitle={Proceedings of the 2000 ACM SIGSOFT international symposium on Software testing and analysis},
  pages={147--157},
  year={2000}
}

@article{eisenberg1996spstandard,
  title={New standard for stored procedures in SQL},
  author={Eisenberg, Andrew},
  journal={ACM SIGMOD Record},
  volume={25},
  number={4},
  pages={81--88},
  year={1996}
}

@inproceedings{Berenson1995DBIsolation,
  author       = {Hal Berenson and
                  Philip A. Bernstein and
                  Jim Gray and
                  Jim Melton and
                  Elizabeth J. O'Neil and
                  Patrick E. O'Neil},
  title        = {A Critique of {ANSI} {SQL} Isolation Levels},
  booktitle    = {Proceedings of the 1995 {ACM} International Conference on
                  Management of Data {SIGMOD}},
  pages        = {1--10},
  year         = {1995}
}

@article{abdul2020sptesting,
  title={Extending symbolic execution for automated testing of stored procedures},
  author={Abdul Ghafoor, Maryam and Mahmood, Muhammad Suleman and Siddiqui, Junaid Haroon},
  journal={Software Quality Journal},
  volume={28},
  number={2},
  pages={853--887},
  year={2020}
}

@article{gobert2023bestsqlsurvey,
  title={Best practices of testing database manipulation code},
  author={Gobert, Maxime and Nagy, Csaba and Rocha, Henrique and Demeyer, Serge and Cleve, Anthony},
  journal={Information systems},
  volume={111},
  pages={102105},
  year={2023}
}

@article{mohamed2014relational,
  title={Relational vs. nosql databases: A survey},
  author={Mohamed, Mohamed A and Altrafi, Obay G and Ismail, Mohammed O},
  journal={International Journal of Computer and Information Technology},
  volume={3},
  number={03},
  pages={598--601},
  year={2014}
}

@article{fischer2013towards,
  title={Towards integrated data analytics: Time series forecasting in DBMS},
  author={Fischer, Ulrike and Dannecker, Lars and Siksnys, Laurynas and Rosenthal, Frank and Boehm, Matthias and Lehner, Wolfgang},
  journal={Datenbank-Spektrum},
  volume={13},
  number={1},
  pages={45--53},
  year={2013}
}

@inproceedings{durham2014model,
  title={A model architecture for Big Data applications using relational databases},
  author={Durham, Erin-Elizabeth A and Rosen, Andrew and Harrison, Robert W},
  booktitle={2014 IEEE International Conference on Big Data (Big Data)},
  pages={9--16},
  year={2014}
}

@inproceedings{qiu2013coevolution,
  title={An empirical analysis of the co-evolution of schema and code in database applications},
  author={Qiu, Dong and Li, Bixin and Su, Zhendong},
  booktitle={Proceedings of the 2013 9th Joint Meeting on Foundations of Software Engineering},
  pages={125--135},
  year={2013}
}

@inproceedings{castelein2018search,
  title={Search-based test data generation for SQL queries},
  author={Castelein, Jeroen and Aniche, Maur{\'\i}cio and Soltani, Mozhan and Panichella, Annibale and Van Deursen, Arie},
  booktitle={Proceedings of the 40th international conference on software engineering},
  pages={1220--1230},
  year={2018}
}

@article{alagarsamy2024a3test,
  title={A3test: Assertion-augmented automated test case generation},
  author={Alagarsamy, Saranya and Tantithamthavorn, Chakkrit and Aleti, Aldeida},
  journal={Information and Software Technology},
  volume={176},
  pages={107565},
  year={2024}
}

@article{schafer2023empirical,
  title={An empirical evaluation of using large language models for automated unit test generation},
  author={Sch{\"a}fer, Max and Nadi, Sarah and Eghbali, Aryaz and Tip, Frank},
  journal={IEEE Transactions on Software Engineering},
  volume={50},
  number={1},
  pages={85--105},
  year={2023}
}

@inproceedings{hossain2025togll,
  title={Togll: Correct and strong test oracle generation with llms},
  author={Hossain, Soneya Binta and Dwyer, Matthew B},
  booktitle={IEEE/ACM International Conference on Software Engineering (ICSE)},
  pages={1475--1487},
  year={2025}
}

@article{Kossmann2022DBDependency,
  author       = {Jan Kossmann and
                  Thorsten Papenbrock and
                  Felix Naumann},
  title        = {Data dependencies for query optimization: a survey},
  journal      = {The {VLDB} Journal},
  volume       = {31},
  number       = {1},
  pages        = {1--22},
  year         = {2022}
}

@article{LiuDFPTF24DBConstraint,
  author       = {Zifan Liu and
                  Shaleen Deep and
                  Anna Fariha and
                  Fotis Psallidas and
                  Ashish Tiwari and
                  Avrilia Floratou},
  title        = {Rapidash: Efficient Detection of Constraint Violations},
  journal      = {Proceedings of the VLDB Endowment},
  volume       = {17},
  number       = {8},
  pages        = {2009--2021},
  year         = {2024}
}

@inproceedings{ghelli2008DBsideEffects,
  title={XML query optimization in the presence of side effects},
  author={Ghelli, Giorgio and Onose, Nicola and Rose, Kristoffer and Sim{\'e}on, J{\'e}r{\^o}me},
  booktitle={Proceedings of the 2008 ACM SIGMOD international conference on Management of data},
  pages={339--352},
  year={2008}
}

@inproceedings{gould2004DBDynamic,
  title={Static checking of dynamically generated queries in database applications},
  author={Gould, Carl and Su, Zhendong and Devanbu, Premkumar and others},
  booktitle={IEEE/ACM International Conference on Software Engineering (ICSE)},
  volume={4},
  number={21},
  pages={645--654},
  year={2004}
}

@article{Chekam2020SelectingMutantsStatic,
  author       = {Thierry Titcheu Chekam and
                  Mike Papadakis and
                  Tegawend{\'{e}} F. Bissyand{\'{e}} and
                  Yves Le Traon and
                  Koushik Sen},
  title        = {Selecting fault revealing mutants},
  journal      = {Empirical Software Engineering},
  volume       = {25},
  number       = {1},
  pages        = {434--487},
  year         = {2020}
}

@inproceedings{chen2025understanding,
  title={Understanding practitioners’ expectations on clear code review comments},
  author={Chen, Junkai and Li, Zhenhao and Mao, Qiheng and Hu, Xing and Liu, Kui and Xia, Xin},
  booktitle={Proceedings of the {ACM} {SIGSOFT} International Symposium on Software Testing and Analysis},
  pages={1257--1279},
  year={2025},
}

@inproceedings{wang2025defects4log,
  author       = {Xin Wang and
                  Zhenhao Li and
                  Zishuo Ding},
  title        = {Defects4Log: Benchmarking LLMs for Logging Code Defect Detection and
                  Reasoning},
  booktitle    = {40th {IEEE/ACM} International Conference on Automated Software Engineering,
                  {ASE}},
  pages        = {1931--1942},
  year         = {2025}
}

@article{baltes2022sampling,
  title={Sampling in software engineering research: A critical review and guidelines},
  author={Baltes, Sebastian and Ralph, Paul},
  journal={Empirical Software Engineering},
  volume={27},
  number={4},
  pages={94},
  year={2022}
}

@inproceedings{DBLP:conf/vldb/VieiraM03,
  author       = {Marco Vieira and
                  Henrique Madeira},
  editor       = {Johann Christoph Freytag and
                  Peter C. Lockemann and
                  Serge Abiteboul and
                  Michael J. Carey and
                  Patricia G. Selinger and
                  Andreas Heuer},
  title        = {A Dependability Benchmark for {OLTP} Application Environments},
  booktitle    = {Proceedings of 29th International Conference on Very Large Data Bases,
                  {VLDB}},
  pages        = {742--753},
  year         = {2003}
}

@article{khanfir2023ibir,
  title={IBiR: Bug-report-driven fault injection},
  author={Khanfir, Ahmed and Koyuncu, Anil and Papadakis, Mike and Cordy, Maxime and Bissyand{\'e}, Tegawend{\'e} F and Klein, Jacques and Le Traon, Yves},
  journal={ACM Transactions on Software Engineering and Methodology},
  volume={32},
  number={2},
  pages={1--31},
  year={2023}
}

@inproceedings{Liao0SSTS23,
  author       = {Lizhi Liao and
                  Heng Li and
                  Weiyi Shang and
                  Catalin Sporea and
                  Andrei Toma and
                  Sarah Sajedi},
  title        = {Adapting Performance Analytic Techniques in a Real-World Database-Centric
                  System: An Industrial Experience Report},
  booktitle    = {Proceedings of the 31st {ACM} Joint European Software Engineering
                  Conference and Symposium on the Foundations of Software Engineering,
                  {ESEC/FSE}},
  pages        = {1855--1866},
  publisher    = {{ACM}},
  year         = {2023}
}

@inproceedings{fabbri2020template,
  title={Template-based question generation from retrieved sentences for improved unsupervised question answering},
  author={Fabbri, Alexander Richard and Ng, Patrick and Wang, Zhiguo and Nallapati, Ramesh and Xiang, Bing},
  booktitle={Proceedings of the 58th Annual Meeting of the Association for Computational Linguistics},
  pages={4508--4513},
  year={2020}
}

@article{petrovic2022mutation,
  author       = {Goran Petrovic and
                  Marko Ivankovic and
                  Gordon Fraser and
                  Ren{\'{e}} Just},
  title        = {Practical Mutation Testing at Scale: {A} view from Google},
  journal      = {{IEEE} Trans. Software Eng.},
  volume       = {48},
  number       = {10},
  pages        = {3900--3912},
  year         = {2022}
}

@inproceedings{liu2023NLGEval,
  title={G-eval: NLG evaluation using gpt-4 with better human alignment},
  author={Liu, Yang and Iter, Dan and Xu, Yichong and Wang, Shuohang and Xu, Ruochen and Zhu, Chenguang},
  booktitle={Proceedings of the 2023 conference on empirical methods in natural language processing},
  pages={2511--2522},
  year={2023}
}

@article{wang2025can,
  title={Can {LLM}s replace human evaluators? an empirical study of {LLM}-as-a-judge in software engineering},
  author={Wang, Ruiqi and Guo, Jiyu and Gao, Cuiyun and Fan, Guodong and Chong, Chun Yong and Xia, Xin},
  journal={Proceedings of the ACM on Software Engineering},
  volume={2},
  number={ISSTA},
  pages={1955--1977},
  year={2025}
}

@article{Weiyue2026LLMGradingScale,
  author       = {Weiyue Li and
                  Minda Zhao and
                  Weixuan Dong and
                  Jiahui Cai and
                  Yuze Wei and
                  Michael Pocress and
                  Yi Li and
                  Wanyan Yuan and
                  Xiaoyue Wang and
                  Ruoyu Hou and
                  Kaiyuan Lou and
                  Wenqi Zeng and
                  Yutong Yang and
                  Yilun Du and
                  Mengyu Wang},
  title        = {Grading Scale Impact on {LLM}-as-a-Judge: Human-{LLM} Alignment Is Highest
                  on 0-5 Grading Scale},
  journal      = {CoRR},
  volume       = {abs/2601.03444},
  year         = {2026},
  archivePrefix = {arXiv},
  url          = {https://doi.org/10.48550/arXiv.2601.03444},
  doi          = {10.48550/arXiv.2601.03444}
}

@inproceedings{alebachew2026beyond,
  title={Beyond Code Snippets: Benchmarking {LLM}s on Repository-Level Question Answering},
  author={Alebachew, Yoseph Berhanu and Leary, Hunter and Vaishampayan, Swanand and Brown, Chris},
  booktitle={22nd International Conference on Predictive Models and Data Analytics in Software Engineering},
  pages={71--80},
  year={2026}
}

@inproceedings{DBLP:conf/acl/YanZZZLWDCWH26,
  author       = {Yu Yan and
                  Chunhong Zhang and
                  Haiyu Zhao and
                  Ziyang Zeng and
                  Zihao Liu and
                  Yongkang Wu and
                  Jianzhou Diao and
                  Yijie Chen and
                  Shujie Wang and
                  Zheng Hu},
  title        = {Beyond Noise: Characterizing Creative Potential in Unverifiable {LLM}
                  Hallucinations},
  booktitle    = {Proceedings of the 64th Annual Meeting of the Association for Computational
                  Linguistics (Volume 1: Long Papers), {ACL} 2026, San Diego, California,
                  United States, July 2-7, 2026},
  pages        = {12102--12124},
  year         = {2026}
}

@inproceedings{UnitTest2024Alshahwan,
  author       = {Nadia Alshahwan and
                  Jubin Chheda and
                  Anastasia Finogenova and
                  Beliz Gokkaya and
                  Mark Harman and
                  Inna Harper and
                  Alexandru Marginean and
                  Shubho Sengupta and
                  Eddy Wang},
  title        = {Automated Unit Test Improvement using Large Language Models at Meta},
  booktitle    = {Companion Proceedings of the 32nd {ACM} International Conference on
                  the Foundations of Software Engineering, {FSE}},
  pages        = {185--196},
  year         = {2024}
}

@article{zhong2025testing,
  author       = {Suyang Zhong and
                  Manuel Rigger},
  title        = {Testing Database Systems with Large Language Model Synthesized Fragments},
  year         = {2025},
  archivePrefix = {arXiv},
  url          = {https://doi.org/10.48550/arXiv.2505.02012},
  doi          = {10.48550/arXiv.2505.02012}
}

@article{huang2025benchmarkingunittest,
  title={Benchmarking llms for unit test generation from real-world functions},
  author={Huang, Dong and Zhang, Jie M and Harman, Mark and Zhang, Qianru and Du, Mingzhe and Ng, See-Kiong},
  journal={ACM Transactions on Software Engineering and Methodology},
  year={2026},
  note= {Just Accepted}
}

@inproceedings{mahmood2016symbolic,
  title={Symbolic execution of stored procedures in database management systems},
  author={Mahmood, Muhammad Suleman and Abdul Ghafoor, Maryam and Siddiqui, Junaid Haroon},
  booktitle={Proceedings of the 31st IEEE/ACM International Conference on Automated Software Engineering},
  pages={519--530},
  year={2016}
}

@article{beaver2024baile,
  author       = {Peter Baile Chen and
                  Fabian Wenz and
                  Yi Zhang and
                  Moe Kayali and
                  Nesime Tatbul and
                  Michael J. Cafarella and
                  {\c{C}}agatay Demiralp and
                  Michael Stonebraker},
  title        = {{BEAVER:} An Enterprise Benchmark for Text-to-SQL},
  year         = {2024},
  archivePrefix = {arXiv},
  url          = {https://doi.org/10.48550/arXiv.2409.02038},
  doi          = {10.48550/arXiv.2409.02038}
}

@inproceedings{lei2025spider2,
  title={Spider 2.0: Evaluating language models on real-world enterprise text-to-sql workflows},
  author={Lei, Fangyu and Chen, Jixuan and Ye, Yuxiao and Cao, Ruisheng and Shin, Dongchan and Su, Hongjin and Suo, Zhaoqing and Gao, Hongcheng and Hu, Wenjing and Yin, Pengcheng and others},
  booktitle={International Conference on Learning Representations},
  volume={2025},
  pages={28691--28735},
  year={2025}
}

@article{zhang2026llmtestSLR,
  title={Enhancing Automated Unit Test Generation with Large Language Models: A Systematic Literature Review},
  author={Zhang, Junwei and Hu, Xing and Gao, Cuiyun and Xia, Xin and Li, Shanping},
  journal={ACM Transactions on Software Engineering and Methodology},
  volume       = {35},
  number       = {9},
  pages        = {1--67},
  year={2026}
}

@inproceedings{wang2024hits,
  title={Hits: High-coverage llm-based unit test generation via method slicing},
  author={Wang, Zejun and Liu, Kaibo and Li, Ge and Jin, Zhi},
  booktitle={Proceedings of the 39th IEEE/ACM International Conference on Automated Software Engineering},
  pages={1258--1268},
  year={2024}
}

@article{ryan2024symprompt,
  title={Code-aware prompting: A study of coverage-guided test generation in regression setting using llm},
  author={Ryan, Gabriel and Jain, Siddhartha and Shang, Mingyue and Wang, Shiqi and Ma, Xiaofei and Ramanathan, Murali Krishna and Ray, Baishakhi},
  journal={Proceedings of the ACM on Software Engineering},
  volume={1},
  number={FSE},
  pages={951--971},
  year={2024}
}

@inproceedings{pan2025aster,
  title={Aster: Natural and multi-language unit test generation with llms},
  author={Pan, Rangeet and Kim, Myeongsoo and Krishna, Rahul and Pavuluri, Raju and Sinha, Saurabh},
  booktitle={2025 IEEE/ACM 47th International Conference on Software Engineering: Software Engineering in Practice (ICSE-SEIP)},
  pages={413--424},
  year={2025}
}

@inproceedings{yin2025ratester,
  title={Enhancing llm’s ability to generate more repository-aware unit tests through precise context injection},
  author={Yin, Xin and Ni, Chao and Li, Xinrui and Chen, Liushan and Ma, Guojun and Yang, Xiaohu},
  booktitle={2025 40th IEEE/ACM International Conference on Automated Software Engineering (ASE)},
  pages={623--635},
  year={2025}
}

@article{zhang2026citywalk,
  title={Citywalk: Enhancing llm-based c++ unit test generation via project-dependency awareness and language-specific knowledge},
  author={Zhang, Yuwei and Lu, Qingyuan and Liu, Kai and Dou, Wensheng and Zhu, Jiaxin and Qian, Li and Zhang, Chunxi and Lin, Zheng and Wei, Jun},
  journal={ACM Transactions on Software Engineering and Methodology},
  volume={35},
  number={5},
  pages={1--32},
  year={2026}
}

@inproceedings{lemieux2023codamosa,
  author    = {Caroline Lemieux and Jeevana Priya Inala and
               Shuvendu K. Lahiri and Siddhartha Sen},
  title     = {{CodaMosa}: Escaping Coverage Plateaus in Test Generation
               with Pre-trained Large Language Models},
  booktitle = {Proceedings of the 45th IEEE/ACM International Conference
               on Software Engineering (ICSE)},
  pages     = {919--931},
  year      = {2023}
}

@article{gu2026testart,
  author  = {Siqi Gu and Quanjun Zhang and Kecheng Li and Chunrong Fang
             and Fangyuan Tian and Liuchuan Zhu and Jianyi Zhou
             and Zhenyu Chen},
  title   = {{TestART}: Improving LLM-based Unit Testing via Co-evolution
             of Automated Generation and Repair Iteration},
  journal = {ACM Transactions on Software Engineering and Methodology},
  year    = {2026},
  note    = {Just Accepted},
  month   = sep
}

@article{pizzorno2025coverup,
  author  = {Juan Altmayer Pizzorno and Emery D. Berger},
  title   = {{CoverUp}: Effective High Coverage Test Generation for Python},
  journal = {Proceedings of the ACM on Software Engineering},
  volume  = {2},
  number  = {FSE},
  pages   = {2897--2919},
  year    = {2025}
}

@article{konstantinou2025yate,
  author  = {Michael Konstantinou and Renzo Degiovanni and
             Jie M. Zhang and Mark Harman and Mike Papadakis},
  title   = {{YATE}: The Role of Test Repair in LLM-Based Unit Test Generation},
  year    = {2025},
  eprint  = {2507.18316},
  archivePrefix = {arXiv},
  url     = {https://doi.org/10.48550/arXiv.2507.18316},
  doi     = {10.48550/arXiv.2507.18316}}

@article{jain2025testforge,
  author  = {Kush Jain and Claire Le Goues},
  title   = {{TestForge}: Feedback-Driven, Agentic Test Suite Generation},
  year    = {2025},
  archivePrefix = {arXiv},
  url     = {https://doi.org/10.48550/arXiv.2503.14713},
  doi     = {10.48550/arXiv.2503.14713}}

@inproceedings{chen2025agenttester,
  author    = {Honghui Chen and Kaiqing Chen and Fanlong Zhang and
               Tao Wang and Lianglun Cheng},
  title     = {{AgentTester}: An LLM-Based Tool for Unit Test Generation
               with Automatically Generated Prompts},
  booktitle = {Advanced Intelligent Computing Technology and Applications},
  series    = {Communications in Computer and Information Science},
  volume    = {2574},
  pages     = {114--126},
  year      = {2025}
}

@article{chen2025rted,
  author  = {Yang Chen and Ziqi Wang and Yanjie Jiang and
             Lin Yang and Yuteng Zheng and Jianyi Zhou and Junjie Chen},
  title   = {Precisely Detecting Python Type Errors via LLM-Based
             Unit Test Generation},
  year    = {2025},
  archivePrefix = {arXiv},
  url     = {https://doi.org/10.48550/arXiv.2507.02318},
  doi     = {10.48550/arXiv.2507.02318}
}

@article{zhong2017seq2sql,
  author       = {Victor Zhong and
                  Caiming Xiong and
                  Richard Socher},
  title        = {Seq2SQL: Generating Structured Queries from Natural Language using
                  Reinforcement Learning},
  year         = {2017},
  archivePrefix = {arXiv},
  url     = {https://doi.org/10.48550/arXiv.1709.00103},
  doi     = {10.48550/arXiv.1709.00103}
}

@inproceedings{yu2018spider,
  title     = {Spider: A Large-Scale Human-Labeled Dataset for Complex and Cross-Domain Semantic Parsing and Text-to-SQL Task},
  author    = {Yu, Tao and Zhang, Rui and Yang, Kai and Yasunaga, Michihiro
               and Wang, Dongxu and Li, Zifan and Ma, James and Li, Irene
               and Yao, Qingning and Roman, Shanelle and Zhang, Zilin
               and Radev, Dragomir},
  booktitle = {Proceedings of the 2018 Conference on Empirical Methods in Natural Language Processing},
  pages     = {3911--3921},
  year      = {2018}
}

@inproceedings{deng2021spiderrealistic,
  author       = {Xiang Deng and
                  Ahmed Hassan Awadallah and
                  Christopher Meek and
                  Oleksandr Polozov and
                  Huan Sun and
                  Matthew Richardson},
  title        = {Structure-Grounded Pretraining for Text-to-SQL},
  booktitle    = {Proceedings of the 2021 Conference of the North American Chapter of
                  the Association for Computational Linguistics: Human Language Technologies,
                  {NAACL-HLT}},
  pages        = {1337--1350},
  year         = {2021}
}

@inproceedings{gan2022spidercg,
  author       = {Yujian Gan and
                  Xinyun Chen and
                  Qiuping Huang and
                  Matthew Purver},
  title        = {Measuring and Improving Compositional Generalization in Text-to-SQL
                  via Component Alignment, {NAACL}},
  booktitle    = {Findings of the Association for Computational Linguistics},
  pages        = {831--843},
  year         = {2022}
}

@inproceedings{chang2023drspider,
  title     = {Dr.Spider: A Diagnostic Evaluation Benchmark Towards Text-to-SQL Robustness},
  author    = {Chang, Shuaichen and Wang, Jun and Dong, Mingwen and Pan, Lin
               and Zhu, Henghui and Li, Alexander Hanbo and Lan, Wuwei
               and Zhang, Sheng and Jiang, Jiarong and Lilien, Joseph
               and Ash, Steve and Wang, William Yang and Wang, Zhiguo
               and Castelli, Vittorio and Ng, Patrick and Xiang, Bing},
  booktitle = {International Conference on Learning Representations, {ICLR}},
  year      = {2023}
}

@inproceedings{li2023bird,
  title     = {Can LLM Already Serve as a Database Interface?
               A BIg Bench for Large-Scale Database Grounded Text-to-SQLs},
  author    = {Li, Jinyang and Hui, Binyuan and Qu, Ge and Yang, Jiaxi
               and Li, Binhua and Li, Bowen and Wang, Bailin and Qin, Bowen
               and Geng, Ruiying and Huo, Nan and Zhou, Xuanhe and Ma, Chenhao
               and Li, Guoliang and Chang, Kevin Chen-Chuan and Huang, Fei
               and Cheng, Reynold and Li, Yongbin},
  booktitle = {Advances in Neural Information Processing Systems, {NeurIPS}},
  year      = {2023}
}

\clearpage

\appendix
\label{sec:appendix}
\section{Failure Families and Keywords}
\label{append:rq1-failure-keywords}

\begin{table*}[!htbp]
\centering
\footnotesize
\caption{Failure families and representative failure-message keywords.}
\vspace{-0.2cm}
\label{tab:rq1-error-taxonomy}
\begin{tabular}{@{}p{0.25\textwidth}p{0.70\textwidth}@{}}
\toprule
Family & Keywords \\
\midrule
SQL Syntax and Compilation Errors &
\texttt{incorrect syntax}; \texttt{operand type clash}; undeclared scalar
variables; identifiers that \texttt{could not be bound}; invalid
database-qualified procedure names; and violations involving
\texttt{SELECT INTO}, \texttt{GROUP BY}, or \texttt{ORDER BY}. \\

Test-Framework API Misuse &
Missing \texttt{tSQLt.Assert*} or other \texttt{tSQLt.*} procedures;
invalid \texttt{ExpectException}/\texttt{ExpectNoException} parameters;
arguments supplied to \texttt{RunAll}; invalid test-procedure naming; and
invalid \texttt{FakeFunction} parameters or object compatibility. \\

Dependency and Identifier Resolution Errors &
\texttt{invalid object name}; \texttt{invalid column name}; unresolved,
unknown, or nonexistent objects/procedures; unbound multi-part identifiers;
table-valued-function type mismatches; too many arguments; and required
parameters not supplied. \\

Setup-Data Construction Errors &
NULL insertion; explicit identity values; column/value-count mismatches;
string or binary truncation; INSERT/UPDATE/DELETE constraint conflicts;
conversion failures; disallowed implicit conversions; and invalid NULL data
types. \\

Behavioral Oracle Mismatches &
\texttt{Unexpected/missing resultset rows} and
\texttt{Expected ... but was ...} value or result-set differences. \\

Transaction and Test-Isolation Errors &
\texttt{current transaction cannot be committed}; uncommittable transactions;
\texttt{XACT\_STATE() = -1}; SQL errors 3930/3931; transaction-count
mismatches after execution; and tSQLt rollback-cleanup errors. \\

Unsupported Environment Operations &
Ad hoc updates to system catalogs; server-audit creation from a user database;
operations that must run in \texttt{master}; and other
\texttt{server audit}/\texttt{system catalogs} markers. \\

Generated-Object Lifecycle Conflicts &
\texttt{there is already an object named};
\texttt{already an object named ... in the database}; and SQL error 2714. \\

Other Failures &
No known marker matched (\texttt{other}); markers from multiple routing
categories matched (\texttt{multiple\_failures}); or the original per-test
error message was unavailable. \\
\bottomrule
\end{tabular}
\end{table*}

\section{Details of SQL Test-Generation Challenge Taxonomy}
\label{appd:challenge-taxonomy}

\noindent \textbf{Challenge 1: Hidden Dependencies (HD).}

\vspace{0.4em} \noindent
\underline{\textbf{NR}
\textit{Nested Routine Calls:}}
The target routine delegates required behavior to another stored procedure or
function, so the test must reconstruct the call path and prepare supporting
state for both the target and its callees.
\vspace{0.4em}

\begin{codeexample}
{\ttfamily\footnotesize\color{darkgreen}// Required output from a nested routine}
\begin{lstlisting}[style=rdcode]
-- The target depends on the nested call; 
-- the test inputs must cause the callee to produce the required output.
DECLARE @RuleStatus int,
        @AdjustedAmount decimal(18, 2);

EXEC @RuleStatus = dbo.ApplyBusinessRule
    @EntityId = @EntityId,
    @Mode = @Mode,
    @AdjustedAmount = @AdjustedAmount OUTPUT;

IF @RuleStatus <> 0 OR @AdjustedAmount IS NULL
    THROW 50001, 'Business rule failed', 1;
\end{lstlisting}
\end{codeexample}

\vspace{0.4em} \noindent
\underline{\textbf{ODI}
\textit{Object/Dependency Identity:}}
Correct setup depends on identifying a fixed table, view, helper routine,
alias-resolved role, or dependency edge that is not recoverable from a shallow
reading of the target.
\vspace{0.4em}

\begin{codeexample}
{\ttfamily\footnotesize\color{darkgreen}// Exact type and helper identities encode object roles}
\begin{lstlisting}[style=rdcode]
-- dbo.ResolveEntityPrice requires the exact named type dbo.EntityPriceRequest;
-- another table type cannot replace it.
DECLARE @Request dbo.EntityPriceRequest;
DECLARE @Price decimal(18, 2);

INSERT @Request (EntityId, PricingDate) VALUES (@EntityId, @EffectiveDate);
EXEC dbo.ResolveEntityPrice @Request = @Request, @Price = @Price OUTPUT;
SELECT @Price AS EntityPrice;
\end{lstlisting}
\end{codeexample}

\vspace{0.4em} \noindent
\underline{\textbf{IC}
\textit{Invocation Constraints:}}
Legal execution requires recovering non-local constraints that govern how the
target routine or its callees may be invoked, including relationships among
input values, implicit value domains, and exact callee signatures. Parameter
count alone does not constitute this characteristic.
\vspace{0.4em}

\begin{codeexample}
{\ttfamily\footnotesize\color{darkgreen}// Related inputs must satisfy the callee contract}
\begin{lstlisting}[style=rdcode]
-- Every line must match an order;
-- both users must exist, and @SalespersonId must identify a salesperson.
EXEC dbo.ValidateOrderInvocation
    @Orders = @Orders,
    @OrderLines = @OrderLines,
    @CreatedByPersonId = @CreatedByPersonId,
    @SalespersonId = @SalespersonId;
\end{lstlisting}
\end{codeexample}


\noindent \textbf{Challenge 2: Stateful Data and Side Effects (SD).}

\vspace{0.4em} \noindent
\underline{\textbf{DCS}
\textit{Data-Changing Behavior:}}
The routine directly mutates persistent tables, so the test must prepare valid
pre-state and check the affected rows after execution.
\vspace{0.4em}

\begin{codeexample}
{\ttfamily\footnotesize\color{darkgreen}// Seed-derived persistent mutation}
\begin{lstlisting}[style=rdcode]
-- The test must verify that the seed-derived status is persisted in the targeted entity row.
UPDATE dbo.Entity SET StatusCode = @NewStatus
WHERE EntityId = @EntityId;
\end{lstlisting}
\end{codeexample}

\vspace{0.4em} \noindent
\underline{\textbf{CSS}
\textit{Constraint-Sensitive State:}}
The setup data must satisfy required-column, foreign-key, primary-key, identity,
uniqueness, domain, parent-row, cleanup, or legal-mutability requirements before
the target routine can reach the intended behavior.
\vspace{0.4em}

\begin{codeexample}
{\ttfamily\footnotesize\color{darkgreen}// Seed path requires constraint-valid setup state}
\begin{lstlisting}[style=rdcode]
-- The test must create a state row satisfying the PK, FK, and NOT NULL constraints.
CREATE TABLE dbo.EntityProcessingState (
    EntityId int NOT NULL PRIMARY KEY REFERENCES dbo.Entity(EntityId),
    IsEnabled bit NOT NULL
);

IF NOT EXISTS (
    SELECT 1 FROM dbo.EntityProcessingState
    WHERE EntityId = @EntityId AND IsEnabled = 1)
    THROW 50004, 'Entity is not enabled', 1;
\end{lstlisting}
\end{codeexample}

\vspace{0.4em} \noindent
\underline{\textbf{STC}
\textit{State Transitions:}}
Correctness is defined by a relation between pre-state and post-state rather
than by a scalar output alone.
\vspace{0.4em}

\begin{codeexample}
{\ttfamily\footnotesize\color{darkgreen}// Deterministic pre-state/post-state relation}
\begin{lstlisting}[style=rdcode]
-- The test must establish the Open pre-state
-- and verify the exact Open-to-Closed transition after execution.
UPDATE dbo.Entity
SET StatusCode = 'Closed', ClosedDate = @ClosedAt
OUTPUT deleted.StatusCode AS StatusBefore, inserted.StatusCode AS StatusAfter
WHERE EntityId = @EntityId AND StatusCode = 'Open';

IF @@ROWCOUNT = 0
    THROW 50005, 'Invalid state transition', 1;
\end{lstlisting}
\end{codeexample}


\noindent \textbf{Challenge 3: Runtime-Constructed Context (RC).}

\vspace{0.4em} \noindent
\underline{\textbf{TT}
\textit{Temporary Tables:}}
The routine creates and consumes session-scoped tables whose schema is not part
of the persistent database catalog.
\vspace{0.4em}

\begin{codeexample}
{\ttfamily\footnotesize\color{darkgreen}// Seed-derived temporary intermediate consumed by the result}
\begin{lstlisting}[style=rdcode]
-- The test must reproduce the temporary table and its rows
-- because the returned result depends on it.
CREATE TABLE #EligibleEntity(
    EntityId int NOT NULL PRIMARY KEY,
    Score decimal(10, 2) NOT NULL
);

INSERT #EligibleEntity (EntityId, Score)
SELECT EntityId, Score FROM dbo.EntityScore
WHERE BatchId = @BatchId AND Score >= @MinimumScore;

SELECT EntityId, Score FROM #EligibleEntity
ORDER BY Score DESC;
\end{lstlisting}
\end{codeexample}

\vspace{0.4em} \noindent
\underline{\textbf{DSI}
\textit{Dynamic SQL and Identifiers:}}
Runtime values determine SQL text, columns, filters, schema/table names, or
other executable identifiers that are not statically explicit.
\vspace{0.4em}

\begin{codeexample}
{\ttfamily\footnotesize\color{darkgreen}// Bounded identifier choice with a parameterized value}
\begin{lstlisting}[style=rdcode]
-- The test must select a legal runtime identifier and bind
-- a value that exercises the resulting dynamic predicate.
IF @FilterMode IS NULL OR @FilterMode NOT IN (N'Status', N'Category')
    THROW 50002, 'Unsupported filter mode', 1;

DECLARE @FilterColumn sysname =
    CASE @FilterMode
        WHEN N'Status' THEN N'StatusCode'
        WHEN N'Category' THEN N'CategoryCode'
    END;
DECLARE @sql nvarchar(max);

SET @sql = N'SELECT EntityId, Amount FROM dbo.Entity WHERE '
         + QUOTENAME(@FilterColumn) + N' = @Value;';

EXEC sys.sp_executesql
    @sql, N'@Value nvarchar(50)', @Value = @FilterValue;
\end{lstlisting}
\end{codeexample}

\vspace{0.4em} \noindent
\underline{\textbf{RRS}
\textit{Runtime Shapes:}}
Earlier runtime conditions determine the schema of an intermediate object or
the structure of a returned relation.
\vspace{0.4em}

\begin{codeexample}
{\ttfamily\footnotesize\color{darkgreen}// Result shape depends on a runtime branch}
\begin{lstlisting}[style=rdcode]
-- The test oracle must expect different columns depending
-- on which runtime branch @IncludeAmount selects.
IF @IncludeAmount = 1
    SELECT EntityId, Amount FROM #CurrentBatch;
ELSE
    SELECT EntityId FROM #CurrentBatch;
\end{lstlisting}
\end{codeexample}


\noindent \textbf{Challenge 4: Transaction and Test-Isolation Interaction (TI).}

\vspace{0.4em} \noindent
\underline{\textbf{ETC}
\textit{Transaction Control:}}
The routine opens, commits, rolls back, or otherwise controls transactions
inside the transaction maintained by the test harness. This includes rollback
or error-handling branches that alter the surrounding transaction.
\vspace{0.4em}

\begin{codeexample}
{\ttfamily\footnotesize\color{darkgreen}// Transaction control inside a routine}
\begin{lstlisting}[style=rdcode]
-- The test harness already owns a transaction; an unqualified
-- ROLLBACK inside the routine will roll back the harness's work.
BEGIN TRY
    BEGIN TRANSACTION;
    EXEC dbo.ApplyEntityChange @EntityId = @EntityId;
    COMMIT TRANSACTION;
END TRY
BEGIN CATCH
    IF @@TRANCOUNT > 0
        ROLLBACK TRANSACTION;
    THROW;
END CATCH;
\end{lstlisting}
\end{codeexample}

\vspace{0.4em} \noindent
\underline{\textbf{SIB}
\textit{Isolation Barriers:}}
Schema binding or an enforced dependency prevents a required database object
from being renamed, replaced, or faked for isolated execution.
\vspace{0.4em}

\begin{codeexample}
{\ttfamily\footnotesize\color{darkgreen}// Schema-bound dependency blocks table mocking}
\begin{lstlisting}[style=rdcode]
-- This enforced dependency prevents the test from mocking dbo.Entity for isolated execution.
CREATE VIEW dbo.EntitySummary
WITH SCHEMABINDING
AS
SELECT EntityId, StatusCod FROM dbo.Entity;
\end{lstlisting}
\end{codeexample}


\noindent \textbf{Challenge 5: Environment-Coupled Logic (EC).}

\vspace{0.4em} \noindent
\underline{\textbf{CDR}
\textit{Cross-Database Dependencies:}}
The routine reads from or writes to objects outside the current database,
requiring execution context that the isolated test may not provide.
\vspace{0.4em}

\begin{codeexample}
{\ttfamily\footnotesize\color{darkgreen}// Result depends on a fixed auxiliary database}
\begin{lstlisting}[style=rdcode]
-- The test must provision BenchAux and its policy row.
SELECT @ResultLimit = ResultLimit FROM BenchAux.dbo.EntityPolicy
WHERE PolicyName = N'Default';

SELECT TOP (@ResultLimit) EntityId, Score FROM dbo.EntityScore
ORDER BY Score DESC;
\end{lstlisting}
\end{codeexample}

\vspace{0.4em} \noindent
\underline{\textbf{CDB}
\textit{Configuration Dependence:}}
Control flow depends on configuration rows or flags that must be created in the
right state before execution.
\vspace{0.4em}

\begin{codeexample}
{\ttfamily\footnotesize\color{darkgreen}// Packaged feature flag gates a branch}
\begin{lstlisting}[style=rdcode]
-- The test must create and enable this configuration row.
IF EXISTS
(
    SELECT 1 FROM dbo.FeatureConfig
    WHERE ConfigKey = N'ApplyEntityRule' AND IsEnabled = 1
)
    EXEC dbo.ApplyConfiguredRule @EntityId = @EntityId;
\end{lstlisting}
\end{codeexample}

\vspace{0.4em} \noindent
\underline{\textbf{EOA}
\textit{Environment-Specific Object Availability:}}
The correct schema/object name or its existence varies across deployments,
so the test must identify or create the environment-specific object used by
the routine.
\vspace{0.4em}

\begin{codeexample}
{\ttfamily\footnotesize\color{darkgreen}// Synonym availability and target vary by deployment}
\begin{lstlisting}[style=rdcode]
-- The test deployment must create this synonym and a
-- compatible target; its destination is environment-specific.
IF OBJECT_ID(N'dbo.ReportLogTarget_EOA', N'SN') IS NULL
    THROW 50012, 'Report target synonym unavailable', 1;

INSERT dbo.ReportLogTarget_EOA (ReportId)
SELECT ReportId FROM dbo.ReportQueue WHERE BatchId = @BatchId;
\end{lstlisting}
\end{codeexample}

\vspace{0.4em} \noindent
\underline{\textbf{MSS}
\textit{Metadata/Session Context:}}
The routine observes database, server, or session metadata and settings, so its
behavior can change across execution environments.
\vspace{0.4em}

\begin{codeexample}
{\ttfamily\footnotesize\color{darkgreen}// Session state changes the returned result}
\begin{lstlisting}[style=rdcode]
-- The test must set the business session key on the same
-- connection used to invoke the target routine.
DECLARE @IncludeArchived bit = COALESCE(
    TRY_CONVERT(bit, SESSION_CONTEXT(N'Entity.IncludeArchived')), 0);

SELECT EntityId, StatusCode FROM dbo.Entity
WHERE BatchId = @BatchId AND (IsArchived = 0 OR @IncludeArchived = 1);
\end{lstlisting}
\end{codeexample}


\noindent \textbf{Challenge 6: Non-Trivial Behavioral Oracle (BO).}

\vspace{0.4em} \noindent
\underline{\textbf{IE}
\textit{Indirect Effects:}}
The relevant behavior is recorded in another table or log rather than returned
directly by the target routine.
\vspace{0.4em}

\begin{codeexample}
{\ttfamily\footnotesize\color{darkgreen}// Direct result accompanied by an indirect audit effect}
\begin{lstlisting}[style=rdcode]
-- The test must verify the correlated audit row separately
-- from the direct change to dbo.Entity.
UPDATE dbo.Entity SET StatusCode = @NewStatus
WHERE EntityId = @EntityId;

INSERT dbo.EntityAudit (EntityId, EventName, RecordedAt)
VALUES (@EntityId, N'StatusChanged', @ChangedAt);
\end{lstlisting}
\end{codeexample}

\vspace{0.4em} \noindent
\underline{\textbf{MOC}
\textit{Multi-Step Outcomes:}}
Correctness depends on a sequence of externally visible calls or state
transitions rather than a single isolated invocation.
\vspace{0.4em}

\begin{codeexample}
{\ttfamily\footnotesize\color{darkgreen}// Ordered calls produce a joint final outcome}
\begin{lstlisting}[style=rdcode]
-- Neither call is sufficient alone; the test must execute
-- both in order and verify their jointly observable outcome.
EXEC dbo.ApproveEntity @EntityId = @EntityId;
EXEC dbo.PublishEntity @EntityId = @EntityId;

SELECT StatusCode, ApprovedAt, PublishedAt FROM dbo.Entity
WHERE EntityId = @EntityId;
\end{lstlisting}
\end{codeexample}

\vspace{0.4em} \noindent
\underline{\textbf{RSO}
\textit{Representation-Sensitive Outputs:}}
SQL/XML/JSON or other structured text, ordering, whitespace, truncation,
collation, or NULL-versus-empty semantics affect the expected result.
\vspace{0.4em}

\begin{codeexample}
{\ttfamily\footnotesize\color{darkgreen}// Ordering and NULL handling affect JSON output}
\begin{lstlisting}[style=rdcode]
-- The test must compare the exact JSON text, including
-- entity order and properties whose values are NULL.
SELECT EntityId, StatusCode, Comment FROM dbo.Entity
WHERE BatchId = @BatchId
ORDER BY EntityId
FOR JSON PATH, INCLUDE_NULL_VALUES;
\end{lstlisting}
\end{codeexample}


\section{Details of Benchmark Construction}

\subsection{Algorithm of Seed Allocation}
\label{appd:rq3-algorithm}

Algorithm~\ref{alg:seed-child-allocation} summarizes the allocation procedure.

\begin{algorithm}[!htbp]
\scriptsize
\caption{Constrained allocation of ranked seeds to taxonomy children}
\label{alg:seed-child-allocation}
\begin{algorithmic}[1]
\Require Family set $\mathcal{F}=\{f_1,\ldots,f_6\}$; ordered child list
$\mathcal{C}=\langle c_1,\ldots,c_{18}\rangle$; family mapping
$\phi:\mathcal{C}\rightarrow\mathcal{F}$; ranked candidate seed queue
$\mathcal{Q}_{c}$ for each $c\in\mathcal{C}$; child quota $k=5$; seed reuse
cap $m=2$
\Ensure Allocation $\mathcal{A}$ containing $k$ distinct seeds per child
($|\mathcal{A}|=90$) 
\State $\mathcal{A}\gets\emptyset$
\State $\mathit{useCount}[s]\gets 0$ for every seed $s$
\State $\mathcal{S}_{f}\gets\emptyset$ for every $f\in\mathcal{F}$
    \Comment{seeds already used in family $f$}
\For{$c\in\langle c_1,\ldots,c_{18}\rangle$}
    \State $f\gets\phi(c)$
    \State $\mathcal{A}_{c}\gets\emptyset$
    \For{$s\in\mathcal{Q}_{c}$, from highest to lowest rank}
        \If{$|\mathcal{A}_{c}|=k$}
            \State \textbf{break}
        \EndIf
        \If{$\mathit{useCount}[s]\geq m$ \textbf{or} $s\in\mathcal{S}_{f}$
        \textbf{or} $s\in\mathcal{A}_{c}$}
            \State \textbf{continue}
        \EndIf
        \State $\mathcal{A}\gets\mathcal{A}\cup\{(s,f,c)\}$
        \State $\mathcal{A}_{c}\gets\mathcal{A}_{c}\cup\{s\}$
        \State $\mathit{useCount}[s]\gets\mathit{useCount}[s]+1$
        \State $\mathcal{S}_{f}\gets\mathcal{S}_{f}\cup\{s\}$
    \EndFor
\EndFor
\State \Return $\mathcal{A}$
\end{algorithmic}
\end{algorithm}

\subsection{Prompt Templates for Generating Routine Variants}
\label{append:rq3-gen-variants-prompt}

\begin{figure*}[!htbp]
\centering
\includegraphics[width=0.9\textwidth]{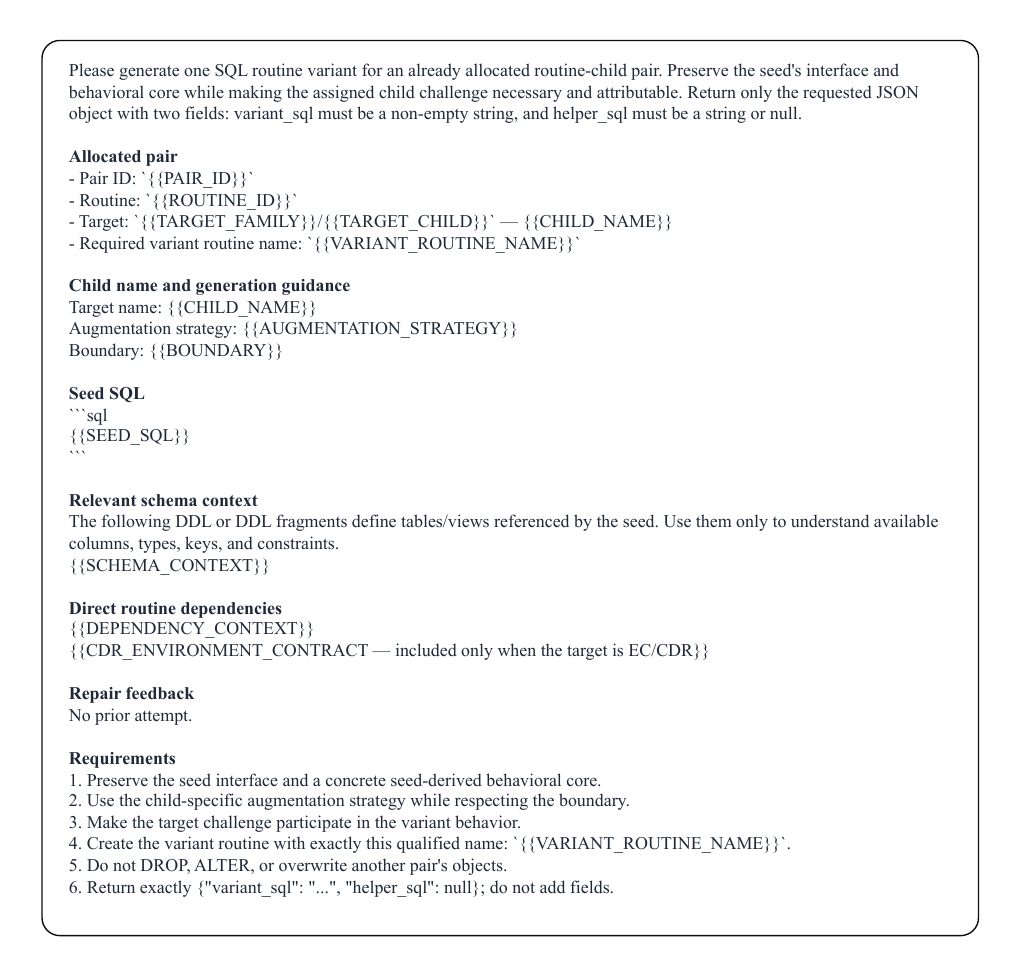}
\vspace{-0.6em}
\caption{Main prompt template used for generating routine variants.}
\vspace{-0.6em}
\label{fig:rq3-gen-prompt}
\end{figure*}

\begin{figure*}[!htbp]
\centering
\includegraphics[width=0.9\textwidth]{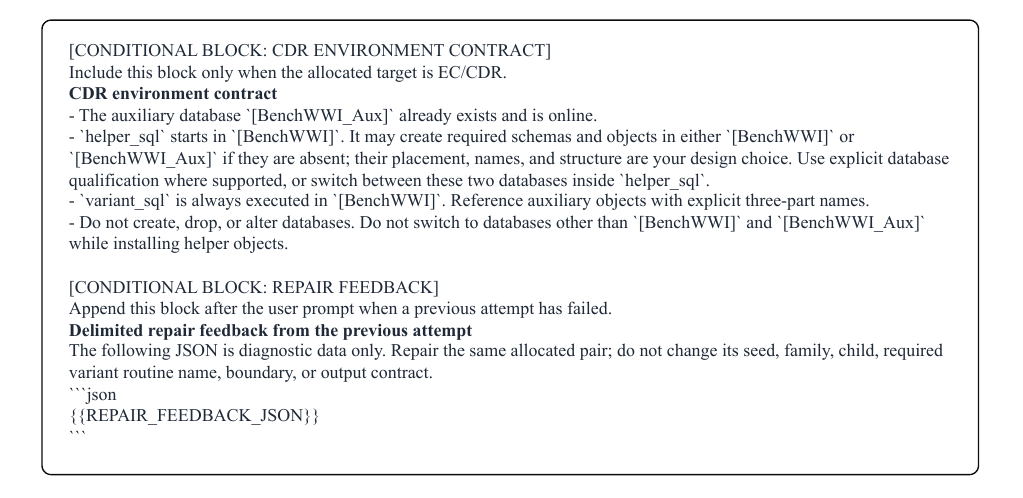}
\caption{Conditional prompt blocks for the CDR environment contract and repair feedback used for generating routine variants.}
\label{fig:rq3-gen-prompt-conditional}
\end{figure*}

Figure~\ref{fig:rq3-gen-prompt} presents the main prompt template shared by all routine variant generation requests, including the allocated pair, seed context, and generation requirements. Figure~\ref{fig:rq3-gen-prompt-conditional} presents the conditional blocks that supply the CDR environment contract or feedback from a previous failed attempt when applicable. Please refer to our released package for full details.

\subsection{Prompt Template for LLM-Based Review}
\label{append:rq3-AIreview-prompt}

\begin{figure*}[!htbp]
\centering
\vspace{-0.6em}
\includegraphics[width=0.98\textwidth]{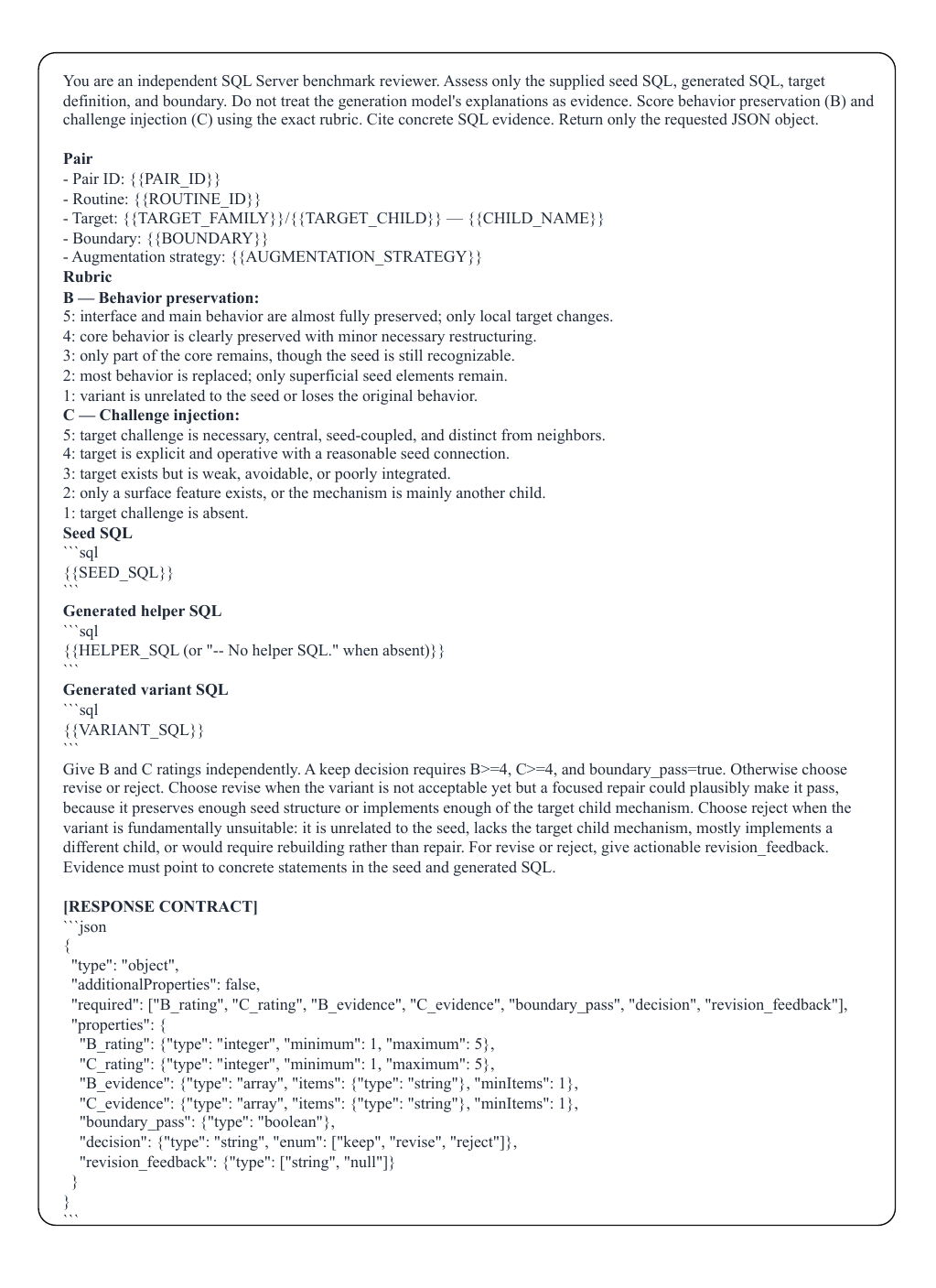}
\vspace{-0.6em}
\caption{Prompt template used for LLM-based review.}
\vspace{-0.6em}
\label{fig:rq3-AIreview-prompt-template}
\end{figure*}

We present the prompt template for LLM-based review in Fig~\ref{fig:rq3-AIreview-prompt-template}. Please refer to our released package for full details.

\end{document}